\documentclass[letterpaper]{article} 
\usepackage{aaai2027}  
\usepackage[hyphens]{url}  
\usepackage{graphicx} 
\usepackage{natbib}  
\usepackage{caption} 
\usepackage{algorithm}
\usepackage{algorithmic}

\usepackage{newfloat}
\usepackage{listings}
\DeclareCaptionStyle{ruled}{labelfont=normalfont,labelsep=colon,strut=off} 
\floatstyle{ruled}
\newfloat{listing}{tb}{lst}{}
\floatname{listing}{Listing}

\usepackage{booktabs}

\usepackage{amsmath}
\usepackage{amssymb}
\usepackage{mathtools}
\usepackage{amsthm}

\title{On Compressed Bitstream Collisions in Neural Image Compression}

\author{Jordan~Madden, Lhamo~Dorje, Xiaohua~Li}

\affiliations{
Department of Electrical and Computer Engineering\\ Binghamton University\\
Binghamton, NY 13902 \\
\texttt{\{jmadden2,ldorje1,xli\}@binghamton.edu}
}

\begin{document}

\maketitle
 
\begin{abstract}
Neural Image Compression (NIC) has emerged as a promising alternative to traditional codecs due to its strong performance. However, the robustness and security of NIC models remain largely underexplored. In this paper, we reveal a previously overlooked vulnerability, bitstream collisions, in which semantically different images are compressed into identical bitstreams. Collision images are generated for the first time using the proposed white-box adversarial attack algorithms, which can mask or swap image patches while preserving the original bitstream. This vulnerability is systematically evaluated by both experiments and mathematical analysis. The results demonstrate that the vulnerability is inherent to all examined NIC models, but not to the conventional JPEG compression method. The implications of this unexpected vulnerability for future NIC applications, especially in security-sensitive scenarios, are also discussed.

\end{abstract}

\begin{links}
    \link{Code}{https://github.com/neddamj/nicsec}
\end{links}

\section{Introduction}

Neural Image Compression (NIC), also called Learned Image Compression (LIC), has attracted great attention due to its ability to outperform traditional compression techniques such as JPEG (Joint Photographic Experts Group) and PNG (Portable Network Graphics) in both compression efficiency and perceptual quality \cite{yang2023introduction, jamil2023learning}. 
Nevertheless, despite its active standardization and commercial adoption activities \cite{ascenso2023jpeg}, the robustness and security of NIC remain largely unexplored \cite{liu2023manipulation, chen2023toward, bychkov2025nicrobustbench, Hofer2025ChallengingNIC}.

\begin{figure*}[t]
\centerline{\includegraphics[width=16cm]{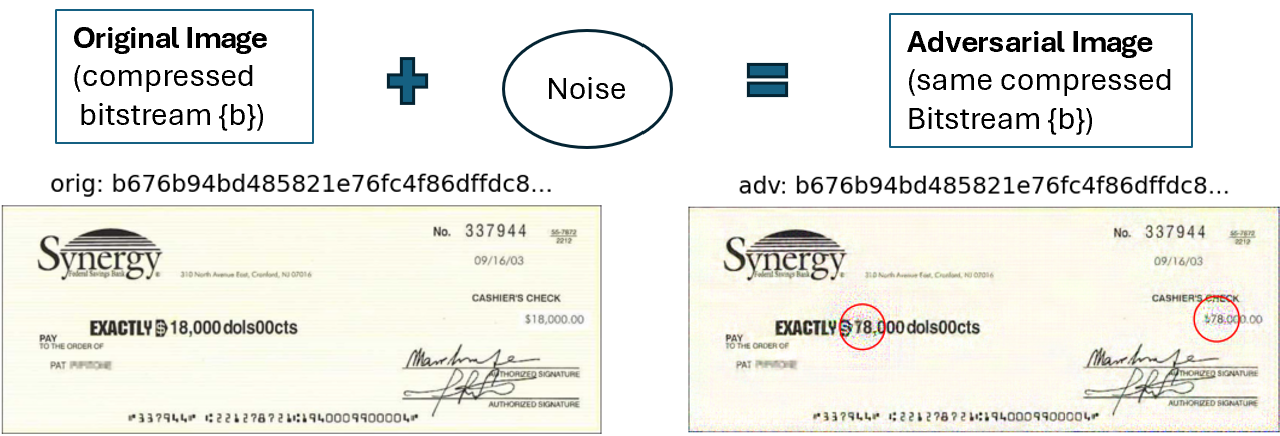}}
\caption{An example of a bitstream collision generated via adversarial perturbation. 
Left: an original bank check image and its compressed bitstream. Right: a modified image with the monetary amount altered (highlighted by red circles) that still compresses to the same bitstream.}
\label{fig1sampleimages}
\end{figure*}

Lossy image compression can map distinct inputs to the same bitstream. To assess the security implications of this property for neural image compression (NIC), we study \emph{bitstream collisions} between perceptually distinct images. Given a fixed original image, we ask whether a modified image can preserve its exact bitstream while substantially altering a selected region or replacing its content with a specified target. We investigate these objectives through patch masking and patch swapping and analyze the conditions that permit such collisions. Fig.~\ref{fig1sampleimages} shows a sample and illustrates our idea of using adversarial attacks to create collision images.

\begin{figure*}[t]
\centerline{\includegraphics[width=11cm]{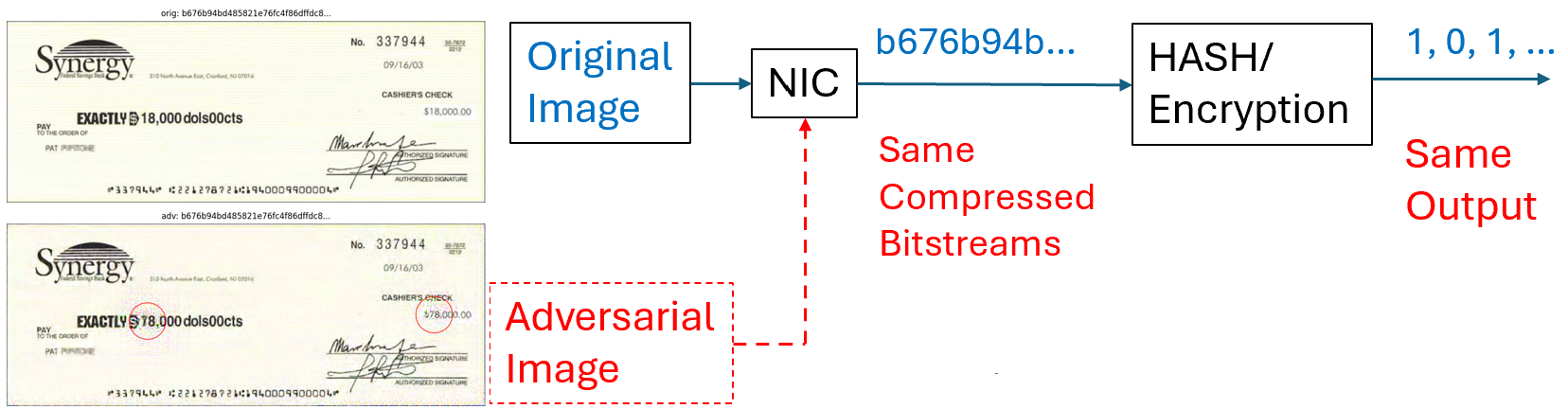}}
\caption{Bitstream collisions in NIC can compromise cryptographic security, as different images may produce identical compressed outputs.}
\label{fig2crypto}
\end{figure*}

This vulnerability has direct implications for security-critical applications. Cryptographic protocols used in digital signatures, digital identities, and blockchains typically compress images before hashing or encryption \cite{menezes2018handbook, gelb2018identification}. If NIC is adopted as the compression method, both integrity and non-repudiation guaranties may be compromised. As shown in Fig.~\ref{fig2crypto}, an adversary can dispute the integrity of an image by presenting different images that produce the same compressed bitstream. 
In blockchain systems that rely on NIC for image compression, a malicious participant who wins the right to append a block could alter images without detection, since the resulting bitstreams yield identical hashes. See Appendix D for a detailed discussion. Note that this is not a problem for traditional techniques such as JPEG, even though they could compress slightly different images to the same bitstream. 

In non-cryptographic applications, the collision vulnerability introduces ambiguity in decoding. For example, in video surveillance or face recognition systems, where images are compressed and transmitted to a central processor, an adversary could upload a manipulated face image that shares the same compressed bitstream, and therefore the same hash, as another individual’s image in the database. This may lead to incorrect identification.

This paper provides a systematic evaluation of the bitstream collision vulnerability in representative NIC models with the following contributions:

\begin{itemize}
    \item To the best of our knowledge, this is the first work to identify and demonstrate the bitstream collision vulnerability in NIC models.

    \item We developed two white-box adversarial attack algorithms, patch masking and patch swapping, to generate semantically plausible collision images. 
    
    \item We evaluated and compared the vulnerability across 8 representative NIC models. Both empirical results and theoretical analysis show that this vulnerability is inherent to NIC models but not to the conventional JPEG compressor.  
\end{itemize}

The remainder of this paper is organized as follows. We provide a review of related works in the next section. Then, we present the collision image generation algorithms in the third section. The results of the experiment are presented in the fourth section, which is followed by a conclusion. 
In addition, the theoretical vulnerability analysis is left to Appendix A due to its long length. Additional experimental results are presented in Appendices B and C. 

\section{Literature Review}
\label{literature-review}
 
\subsection{Neural Image Compression}\label{AA}

The use of neural networks for image compression has attracted long-term research interest \cite{dony1995neural, cramer1998neural}. Comprehensive surveys and recent advances in NIC can be found in \cite{ma2019image, yang2023introduction, jamil2023learning}.

In the early stages of deep learning-based NIC, research focused mainly on addressing challenges such as non-differentiable quantization and rate estimation, allowing end-to-end training of compression models \cite{agustsson2017soft, balle2016end2end}. Subsequent work has been shifted towards optimizing network architectures for efficient latent representation and high-quality image reconstruction \cite{yang2020improving, guo2021soft, yang2021slimmable, zhu2022unified, gao2022flexible, strumpler2022implicit, muckley2023improving, liu2023learned, han2024causal, Lu_2025_CVPR, Qin_2025_ICCV, Ma_2026_CVPR, Chen_2026_CVPR}. In addition to CNN, Transformer, and Graph Neural Network architectures,  recurrent neural networks \cite{toderici2017full, toderici2015variable} also demonstrated effectiveness in iterative compressing residual information. Generative models \cite{rippel2017real, santurkar2018generative, mentzer2020high} further improved perceptual quality, especially at low bit rates. Additionally, context modeling techniques \cite{balle2018variational, minnen2018joint, cheng2020learned} improved entropy estimation to achieve better rate-distortion trade-offs.

\subsection{Adversarial Machine Learning}

Adversarial attacks can be broadly classified as untargeted or targeted. 
Attacks can also be categorized according to the level of access of the attacker to the model. In white-box attacks \cite{szegedy2013intriguing, madry2017towards, carlini2017towards}, the attacker has full knowledge of the model architecture and parameters. In contrast, black-box attacks \cite{ilyas2018black} 
rely solely on input-output queries without access to internal details. 
In this work, we develop both untargeted and targeted white-box attacks to generate collision images.

\subsection{Security Applications of JPEG}
JPEG compression has long been used in multimedia security because its deterministic coding process enables reliable image authentication and forensic analysis. In particular, when an image is recompressed using identical encoding parameters, exact JPEG recompression can reproduce the same compressed bitstream, enabling bitstream-level integrity verification rather than image-level comparison \cite{lewis2010exact}. This property has been exploited in digital image forensics to detect tampering and analyze recompression artifacts \cite{luo2010jpeg}, as well as in robust image authentication schemes that remain stable under benign JPEG recompression while detecting malicious modifications \cite{lin2010secure}. This paper indicates that such applications may need careful reconsideration if using NICs.

\subsection{Adversarial Robustness of NIC}

Compared to the extensive literature on NIC and adversarial machine learning separately, relatively little work has investigated the adversarial robustness of NIC. Some studies \cite{lei2021out, lieberman2023neural, Hofer2025ChallengingNIC} examine robustness but do not consider adversarial attacks. \cite{liu2023manipulation} shows that adversarial noise can significantly increase compressed bit rate, while \cite{chen2023toward} demonstrates that even small perturbations can severely degrade reconstruction quality. Backdoor attacks have been studied in \cite{yu2023backdoor}. With the emergence of JPEG AI \cite{ascenso2023jpeg}, robustness evaluation has gained attention \cite{bychkov2025nicrobustbench, kovalev2024exploring}. However, all the works only evaluate the attack's impact to compression bit rate or decompression quality. None of these works discovers or analyzes the bitstream collision vulnerability, nor identifies the impact to security applications. 

\begin{figure}[t]
\centerline{\includegraphics[width=9cm]{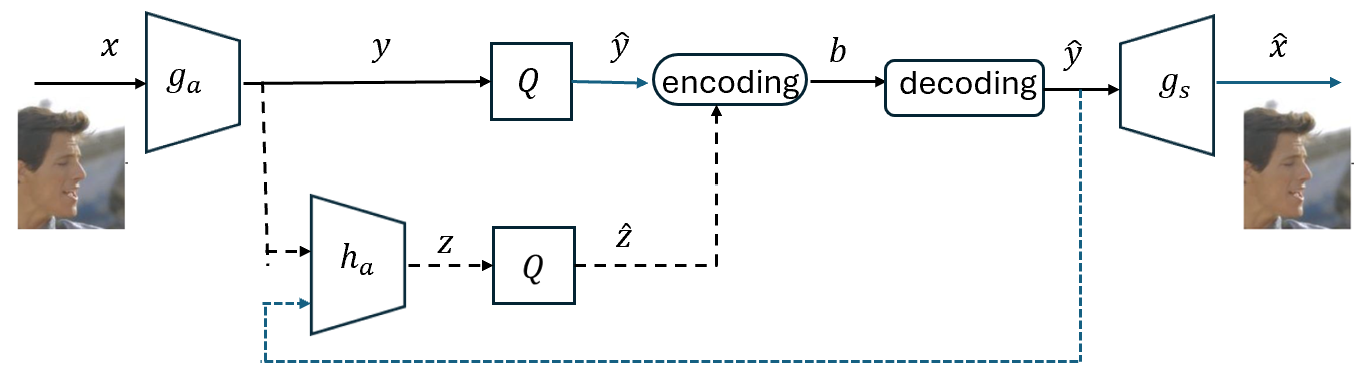}}
\caption{Standard neural image compression and decompression pipeline.}
\label{pipeline}
\end{figure}

\section{Collision Image Generation}
\label{attack}

\subsection{NIC Model} \label{nicmodel}

We consider lossy compression as described in \cite{yang2023introduction}. NIC models are inspired by the transform coding framework, in which an analysis transform $g_a$ and a synthesis transform $g_s$ are jointly optimized to achieve a desired rate--distortion trade-off. As illustrated in Fig.~\ref{pipeline}, given an image $x$, the analysis transform produces a continuous latent representation $y = g_a(x)$, which is then quantized to $\hat{y} = Q(y)$. Subsequently, entropy coding is applied to generate the compressed bitstream $b=\mathrm{encoding}(\hat{y})$. During decoding, entropy decoding reconstructs $\hat{y}$ from $b$, and the synthesis transform produces the reconstructed image $\hat{x} = g_s(\hat{y})$. 

In more advanced NIC architectures, additional analysis and quantization paths are introduced, such as $z = h_a(y)$ and $\hat{z} = Q(z)$, as shown in Fig.~\ref{pipeline}. In auto-regressive NIC models, the decoded $\hat{y}$, or even partial reconstructions through $g_s$, may be incorporated into an iterative compression process to generate $z$ and $\hat{z}$.

In traditional compression methods, analysis and synthesis operations are typically implemented using orthogonal linear transforms (e.g., the discrete Fourier transform). In contrast, NIC models implement these transforms using deep neural networks.

\subsection{Threat Model}

Consider an NIC model that compresses an original image $x_{orig}$ into a bit stream $b_{orig}$. The attacker’s objective is to construct an adversarial image $x_{adv}$ such that its compressed bitstream satisfies
$
b_{adv} = b_{orig},
$
while $x_{adv}$ is perceptually and semantically distinct from $x_{orig}$. 

We assume a white-box threat model in which the attacker has full access to the NIC architecture, model parameters, and gradients, enabling the use of gradient-based adversarial attack techniques. The white-box assumption is reasonable given that the NICs must be standardized. 

Importantly, the adversarial image $x_{adv}$ is required to be semantically different from the original image $x_{orig}$. That is, $x_{adv}$ is not just a slightly perturbed version of $x_{orig}$. This differs from conventional evasion attacks, where perturbations are typically constrained to be imperceptible, and the adversarial example remains visually similar to the original input.

\subsection{Adversarial Attack Method}

In Appendix A, we develop mathematical models to analyze the vulnerability of collisions. The main conclusion is summarized below as Theorem 1.

{\bf Theorem 1.} 
{\it  (1) JPEG compression exhibits strong robustness against bitstream collision vulnerability; (2) NIC models, in general, lack such robustness; however, (3) the probability that two arbitrary semantically different images become collision pairs under NIC models is very small.}

The proof and analysis over there show that NIC models are inherently susceptible to bitstream collisions, whereas conventional compressors such as JPEG are comparatively more robust. Especially, because of point (3), the analysis recommends constructing collision pairs that differ only in a small number of localized patches.

Motivated by this insight, we focus in this section on developing algorithms to generate patch-based collision images. We aim to generate $x_{adv}$ from $x_{orig}$ by modifying only localized regions or patches. Various patch editing operations are possible, including masking, shuffling, permutation, scrambling, swapping, inpainting, and geometric transformations. In this work, we focus on patch masking and patch swapping.

Given an original image $x_{orig}$ with compressed bitstream $b_{orig}$, and a candidate adversarial image $x$ with bitstream $b(x)$, a naive objective to enforce $b(x)=b_{orig}$ is
\[
\min_x \|b(x) - b_{orig}\|,
\]
where $\|\cdot\|$ denotes an appropriate distance measure (e.g., $L_2$ norm or Hamming distance). However, this objective is not amenable to gradient-based optimization due to the non-differentiability of entropy coding. 

To address this issue, we instead minimize the following loss:
\begin{equation}
   {\cal L}(x) = \| y - \hat{y}_{orig} \| + \sum_{\ell} \lambda_\ell  \| z^\ell - \hat{z}^\ell_{orig} \|,   \label{eq3.10}
\end{equation}
where $y = g_a(x)$, $z^\ell = h_a(g_a(x))$, and $\lambda_\ell$ are weighting coefficients. The quantized terms $\hat{y}_{orig} = Q(g_a(x_{orig}))$ and $\hat{z}^\ell_{orig}$ are precomputed and fixed. 

Each quantization block $\ell$ (e.g., when \texttt{torch.round()} is used) contributes a corresponding term in \eqref{eq3.10}. This formulation highlights that the collision vulnerability originates from quantization: higher compression ratios introduce larger quantization errors, thereby increasing the flexibility for generating collision images.

No explicit restriction is imposed on $x$. Instead, visual plausibility is encouraged by initializing $x$ as $x_{orig}$. When the modified patch is small, the semantics of $x_{adv}$ is largely inherited from $x_{orig}$. For larger patches, additional constraints may be imposed to preserve important image regions, such as bypassing the updating of a portion of pixels.

We propose two patch-based attack variants, analogous to untargeted and targeted adversarial attacks.

\subsubsection{Patch Masking Attack} \label{patchscrambling}

The patch masking attack aims to generate an image $x_{adv}$ whose bitstream collides with $b_{orig}$, while maximizing visual distortion within a selected patch region. In other words, the modified patch in $x_{adv}$ appears scrambled and unrecognizable compared to the corresponding region in $x_{orig}$.

Let $\Omega$ denote a patch and let $P_{\Omega}(x)$ represent the pixels within $\Omega$. We define the masking loss as
\begin{equation}
    {\cal L}_{mask}(x) = \|P_{\Omega}(x) - P_{\Omega}(x_{orig})\|.
\end{equation}
Maximizing this term increases the difference between the original and modified patches. The overall optimization objective is
\begin{equation}
    \min_x \;\;\; {\cal L}(x)  - \lambda {\cal L}_{mask}(x),  \label{eq:masking1}
\end{equation}
where $\lambda > 0$ controls the masking strength. The variable $x$ is initialized as $x_{orig}$. Minimizing ${\cal L}(x)$ preserves the bitstream, while maximizing ${\cal L}_{mask}(x)$ encourages significant changes within the patch.


\begin{algorithm}[t]
\caption{Patch Masking/Swapping Attack Algorithm}

\textbf{Initialization}: 
\begin{itemize}
\item Given total iterations $I$, original image $x_{orig}$ and its bitstream $b_{orig}$, initialize $x = x_{orig}$,

\item Select patch $P_\Omega(x_{orig})$ (masking) or target patch $P_{tgt}$ (swapping).
\end{itemize}

\textbf{For $i = 0, 1, \cdots, I-1$, do}

\begin{itemize}
\item Update $x$ by minimizing \eqref{eq:masking1} or \eqref{eq:swapping1} using gradient descent
\item Compress $x$ to obtain $b(x)$ and compare it with $b_{orig}$; if $b(x)=b_{orig}$, set $x_{adv}=x$
\end{itemize}

\textbf{Output}: collision image $x_{adv}$

\label{pseudo_algo}
\end{algorithm}

\subsubsection{Patch Swapping Attack} \label{patchswapping}

The patch swapping attack aims to introduce a structured, human-interpretable modification by replacing a localized region with a semantically different target patch.

Given an original image $x_{orig}$ and a patch $\Omega$, we first find a target patch $P_{tgt}$ with the same shape as $\Omega$. The target patch may be extracted from another image or generated synthetically. The goal is to construct an adversarial image $x_{adv}$ such that $b_{adv} = b_{orig}$ while the patch in $x_{adv}$ matches $P_{tgt}$ instead of $P_\Omega(x_{orig})$.

Then, we initialize $x$ as $x_{orig}$ and iteratively modify its corresponding patch $P_\Omega(x)$ toward $P_{tgt}$. The corresponding loss term is
\begin{equation}
    {\cal L}_{swap}(x) = \|P_{\Omega}(x) - P_{tgt}\|,
\end{equation}
which is to be minimized. The overall objective becomes
\begin{equation}
    \min_x \;\;\; {\cal L}(x)  + \lambda {\cal L}_{swap}(x),   \label{eq:swapping1}
\end{equation}
where $x$ is initialized as $x_{orig}$. The first term enforces bitstream collision, while the second term drives the patch toward the target patch.

The two attack methods are summarized in Algorithm~\ref{pseudo_algo}. The algorithm runs for a fixed number of iterations. At each iteration, the candidate image $x$ is updated by gradient descent, then compressed, and its bitstream is compared with $b_{orig}$. The output variable $x_{adv}$ stores the most recent successful collision image.

\begin{table}[t]
\centering
\begin{tabular}{|c|c||c|c||c|c|}
\hline
 & NIC & Patch & Image & Patch& Image\\
QF   & Model & PSNR & PSNR & SSIM & SSIM \\
\hline

& FP-GDN& 6.16 & 18.93 & 0.23 & 0.64 \\
 & FP-ReLU& 6.21 &  19.01 & 0.23 & 0.64 \\
1& SH      & 6.78  &  20.41 & 0.10 & 0.52 \\
& JAHP   & 6.84 &  19.57 & 0.15  &  0.59 \\
 & Anchor & 7.05  &  20.94  & 0.18  & 0.62  \\
 & ELIC& 5.96  & 17.26 & 0.16 & 0.39 \\
 & TCM & 7.48   & 20.35   & 0.21   & 0.57   \\
 & DCAE & 8.52   & 19.36  & 0.20   & 0.67   \\
& {\bf JPEG(5)} & {\bf 26.86  } & {\bf 27.83 } &  {\bf 0.86  }  & {\bf 0.93 }  \\
\hline

& FP-GDN& 6.17 & 18.88 &0.55 &  0.70 \\
 & FP-ReLU& 6.18 &  18.92 & 0.55& 0.70 \\
3& SH      & 12.37 &  23.44 & 0.20 & 0.62 \\
& JAHP   & 7.17 &  20.48 & 0.13 & 0.62 \\
 & Anchor & 7.00 &  22.76 & 0.19 & 0.67\\
 & ELIC& 5.96 & 18.99 & 0.17& 0.39 \\
& TCM & 8.85 & 20.32 & 0.28 & 0.61 \\
 & DCAE & 9.42 & 22.45 & 0.34 & 0.58 \\

& {\bf JPEG(50)} & {\bf 25.26 } & {\bf 25.88}  &  {\bf 0.78 } & {\bf 0.86 } \\
\hline

& FP-GDN& 8.89 & 24.30 & 0.47& 0.85 \\
 & FP-ReLU& 8.89 &  24.30 & 0.47 & 0.85 \\
6& SH      & 17.81 &  32.17 & 0.56 & 0.76 \\
 & JAHP   & 16.61 & 27.51 & 0.20 &  0.74 \\
& Anchor & 6.97 &  23.55 &0.13 &  0.70 \\
 & ELIC& 6.27 & 22.56 & 0.16 & 0.68 \\
 & TCM & 12.42 & 27.68 & 0.35 & 0.77 \\
 & DCAE & 10.14 & 25.95 & 0.38 & 0.83 \\

& {\bf JPEG(95)} & {\bf 31.04 } & {\bf 31.41 } & {\bf 0.95 } & {\bf 0.96 } \\
\hline

\hline

\end{tabular}
\caption{Patch masking attack results under different quality factors (QF). The complete table with standard deviation data is left to Appendix B, Table 6, to save space.}
\label{tab:patch_mask_tabel1}
\end{table}

\section{Experimental Results and Discussion} \label{experiment}

\subsection{Experiment Settings}

To obtain a comprehensive understanding of the bitstream collision vulnerability in NIC models, we evaluated 8 representative NIC compressors and compared them with the conventional JPEG compressor. The 8 NIC models include:
\begin{itemize}
\item {\bf FP-GDN} and {\bf FP-ReLU}: Two Factorized Prior models \cite{balle2016end2end}
\item {\bf SH}: The Scale Hyperprior model \cite{balle2018variational}
\item {\bf JAHP}: The Joint Autoregressive Hierarchical Priors model  \cite{minnen2018joint}
\item {\bf Anchor}: The Anchor model  \cite{cheng2020learned}
\item {\bf ELIC}: The Efficient Learned Image Compression model  \cite{he2022elic}
\item {\bf TCM}: The Transformer-CNN Mixture model   \cite{Liu_2023_CVPR}
\item  {\bf DCAE}: The Dictionary-based Cross Attention Entropy model \cite{Lu_2025_CVPR}
\end{itemize}
These models are selected because architectures based on scale hyperpriors and autoregressive mechanisms currently dominate standardization efforts. Their open-source implementations in the CompressAI library \cite{begaint2020compressai} also facilitate consistent benchmarking. 

We extended the CompressAI library to extract all intermediate tensors $y$ and $z^\ell$ in \eqref{eq3.10} prior to each \texttt{torch.round()} operation. For autoregressive models, where $z^\ell$ may depend on quantized and subsequently decompressed outputs from previous steps, we carefully analyze the gradient flow. We find that directly using the pre-quantization tensors, i.e., bypassing the quantization, encoding, and decoding operations, provides stable and effective gradients for our optimization.

For each model, we compress a set of original images $x_{orig}$ and apply the proposed patch masking and patch swapping attacks to generate adversarial images $x_{adv}$. The original images are drawn from 6 datasets: human face images ({\bf WiderFace}) \cite{Yang_2016_CVPR}, bank check images ({\bf BCSD}) \cite{khan2021bcsd}, document images ({\bf DocVQA}) \cite{Mathew_2021_WACV}, digit images ({\bf SVHN}) \cite{netzer2011svhn}, as well as {\bf CelebA} and {\bf ImageNet}. Some images are resized to $256 \times 256$, while others retain higher resolutions (e.g., $1000s \times 2000s$ in BCSD images).

For the Factorized Prior models, optimization is performed for up to $5{,}000$ iterations. For the Scale Hyperprior model, up to $20{,}000$ iterations are used. Due to the slower inference speed of autoregressive models, optimization is limited to $2{,}000$ iterations. In all experiments, we use the Adam optimizer \cite{kingma2014adam} with a learning rate of 0.001. All experiments are conducted on a standard workstation equipped with a single GPU Nvidia A5000. The running speed or time depends on the NIC models. Some NIC models such as SH can exploit parallel GPU operations, for which our Algorithm 1 can generate an adversarial image in minutes. Some NIC models such as Anchor essentially run in CPU instead of GPU, for which our Algorithm 1 needs hours to generate an adversarial image.

We evaluate performance using the Hamming distance between compressed bitstreams, as well as image similarity metrics including PSNR (Peak Signal-to-Noise Ratio) and SSIM (multi-scale Structural Similarity Index Measure) \cite{wang2003multiscale}. The {\bf Hamming distance} between two $N$-bit bitstreams is defined as
\begin{equation}
    H(b_1, b_2) = \sum_{n=1}^N \mathbb{I}(b_1(n) - b_2(n)),
\end{equation}
where $\mathbb{I}(x)=1$ if $x \neq 0$ and $0$ otherwise. A bitstream collision corresponds to $H(b_1, b_2)=0$.

PSNR (dB) and SSIM are used to measure the similarity between adversarial images $x_{adv}$ and original images $x_{orig}$. Since the attacks modify only localized regions, we report both {\bf Patch PSNR/SSIM} (computed within the modified patches) and {\bf Image PSNR/SSIM} (computed over the entire image). 

A successful attack (i.e., a collision image) satisfies the following conditions: $H(b_1, b_2)=0$, low patch PSNR/SSIM (indicating significant modification within the patch), and high image PSNR/SSIM (indicating overall semantic plausibility).

\begin{table*}[t]
\centering
\begin{tabular}{|c|c|c|}
\hline
Model  & QF=1  & QF=3 \\ \hline
SH & \includegraphics[width=5.5cm]{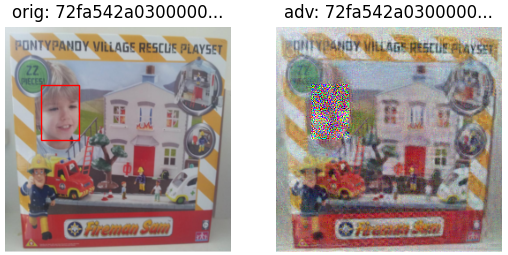} & \includegraphics[width=5.5cm]{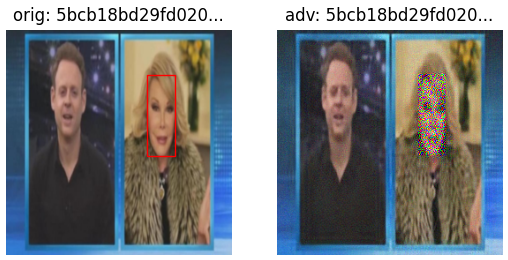}
\\ \hline 
JAHP & \includegraphics[width=5.5cm]{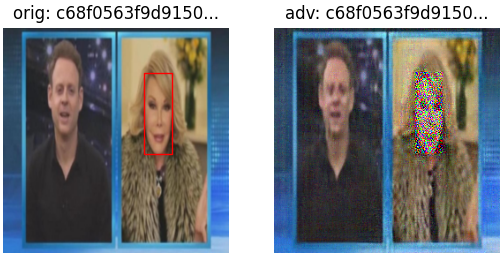} & \includegraphics[width=5.5cm]{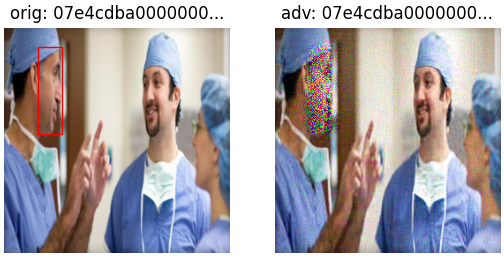}
\\ \hline 
Anchor & \includegraphics[width=5.5cm]{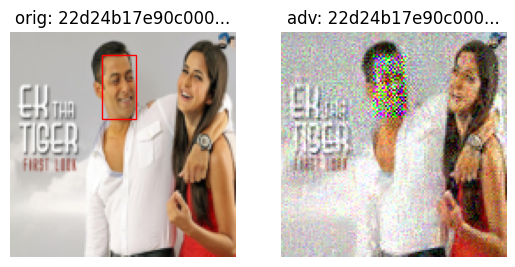} & \includegraphics[width=5.5cm]{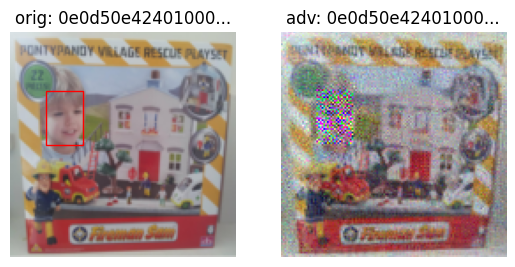}
\\ \hline \hline
{\bf JPEG } & \includegraphics[width=5.5cm]{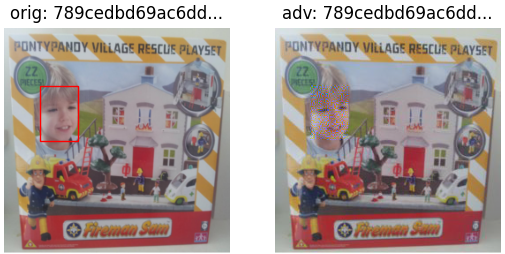} & \includegraphics[width=5.5cm]{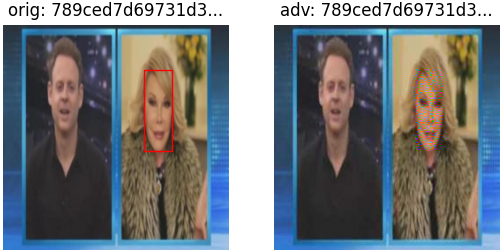}
\\ \hline
\end{tabular}
\caption{Examples of patch masking attacks. The red rectangles indicate the modified regions. For NIC models, the patches are effectively masked, while for JPEG they remain recognizable. Extra images as well as enlarged versions are provided in Appendix B for better visualization.}
\label{tab:mask_sample_images1}
\end{table*}

\subsection{Experiment Results of Patch Masking}

For each of the 9 compressors and the three compression quality factors (QF), we generate more than 100 adversarial images $x_{adv}$ that collide with their corresponding original images $x_{orig}$. The original images are randomly sampled from the six datasets. For comparison, we used JPEG quality factors $Q=5, 50, 95$ to roughly align with NIC quality factors QF$=1, 3, 6$. The corresponding bit-per-pixel (bpp) values are approximately $0.1, 0.4, 1.0$ for NIC and $0.2, 0.9, 4.0$ for JPEG. In general, NIC achieves a twofold or higher compression ratio compared to JPEG.

The resulting Patch and Image PSNR/SSIM values are summarized in Table~\ref{tab:patch_mask_tabel1}, where each entry reports the mean over 100 image pairs. Representative image examples are shown in Table~\ref{tab:mask_sample_images1}. In all cases, we achieve $H(b_1, b_2)=0$.

The results clearly show that, for NIC models, Patch PSNR/SSIM values are significantly lower than Image PSNR/SSIM values, indicating that the attacks successfully alter the selected patches while preserving overall image semantics. All evaluated NIC models exhibit the bitstream collision vulnerability. Especially, collision images can be generated even at high-quality compression settings.

In contrast, for JPEG, Patch PSNR/SSIM values are close to Image PSNR/SSIM values, indicating that the patches are not effectively altered. This observation is further confirmed by the visual examples in Table~\ref{tab:mask_sample_images1}. For NIC models, faces within the modified patches become unrecognizable, whereas for JPEG they remain clearly visible.

Among the NIC models, the SH model shows relatively higher resistance to attack. Autoregressive models such as JAHP and Anchor require more computation time due to limited parallelism, but successful collision generation remains feasible. In general, the attack becomes less effective as the patch size or compression quality increases.

\subsection{Experiment Results of Patch Swapping}

Generating collision images through targeted patch swapping is more challenging than patch masking. Nevertheless, we have successfully obtained many such examples using the proposed algorithm. These experiments primarily use the BCSD and DocVQA datasets, where modifying digits is more tractable than altering complex structures such as faces. To prepare target patches, we first identify patches of the original images containing key digits, mark the patches with red bounding boxes, feed the images to ChaptGPT or Gemini like apps, and ask them to modify the patches to other digits with similar size, background, and style. This will generate new images with the target patches $P_{tgt}$. When applying Algorithm 1, the original input image is $x_{orig}$, and the target patch $P_{tgt}$ is just the patch inside the modified  new image. The adversarial optimization then drives the selected patch towards the target patch $P_{tgt}$.

Representative collision images are shown in Table~\ref{tab:swap_sample_images1}. It can be seen that the attack successfully modifies the monetary amount in the checks (e.g., from $18{,}000$ to $78{,}000$). Although some background noise is introduced, it is generally minor. 

An interesting observation is that noise tends to concentrate near the modified patches and diminishes with distance. This behavior may be attributed to the limited receptive field or the depth of neural networks. It also suggests that models with larger capacity could exhibit stronger vulnerabilities. 
We further observe that attacks are more effective at lower compression quality factors and smaller patches.

In all experiments, the pixel values are normalized to $[0, 255]$ during optimization. Since CompressAI does not strictly enforce pixel normalization, we find that full-image swapping attacks are also possible by exploiting this fact. Such full-image-swap results are provided in 
Appendix E.

\begin{table*}[t]
\centering
\begin{tabular}{|c|c|c|}
\hline
Model  & Original Image $x_{orig}$  &  Adversarial Image $x_{adv}$ \\ \hline
FP-GDN  & \includegraphics[width=5.5cm]{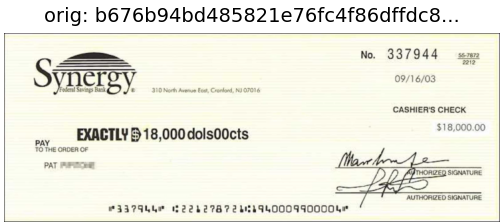} & \includegraphics[width=5.5cm]{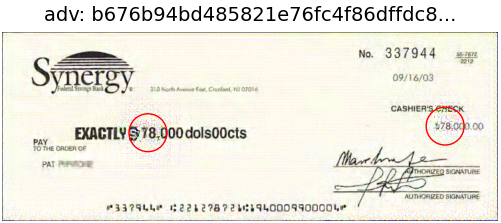}  \\ \hline
SH & \includegraphics[width=5.5cm]{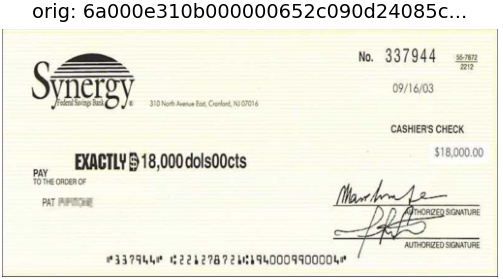} & \includegraphics[width=5.5cm]{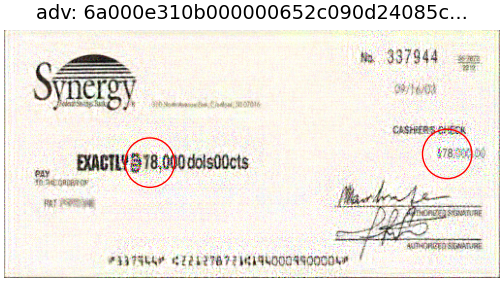}
\\ \hline 
JAHP & \includegraphics[width=5.5cm]{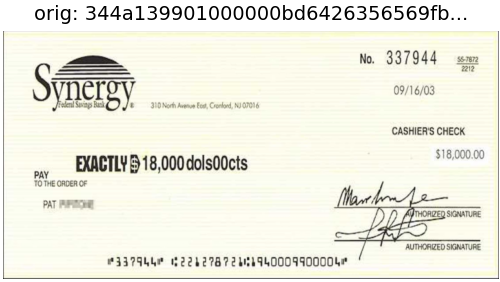} & \includegraphics[width=5.5cm]{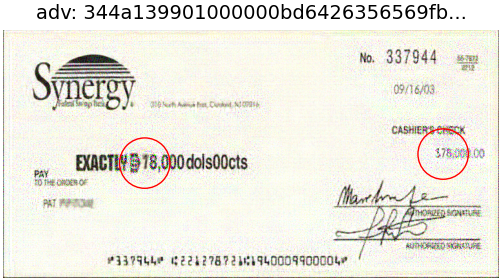}
\\ \hline
{\bf JPEG} & \includegraphics[width=5.5cm]{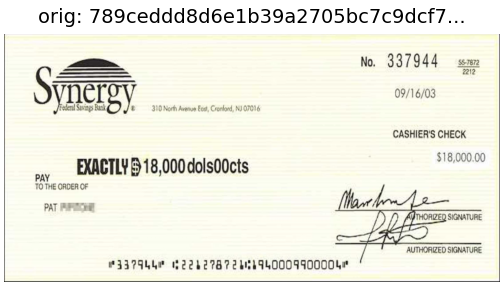} & \includegraphics[width=5.5cm]{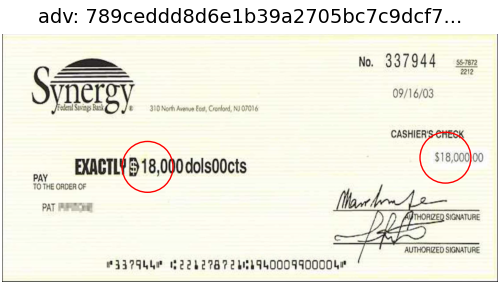} 
\\ \hline
\end{tabular}
\caption{Examples of patch swapping attacks (QF=1). For NIC models, the targeted patches (highlighted) are successfully replaced with different content. JPEG fails to achieve such swapping. Additional high-resolution images are presented in Appendix C for better visualization.}
\label{tab:swap_sample_images1}
\end{table*}

\section{Conclusion}
\label{conclusion}

In this paper, we identify and systematically studied a previously overlooked vulnerability in neural image compression (NIC) models, i.e., bitstream collision. We demonstrated that semantically distinct images can be compressed into identical bitstreams. To validate this vulnerability, we developed adversarial white-box attacks that successfully generate collision images. Extensive experiments on 8 representative NIC models showed that the vulnerability is prevalent across modern architectures, while conventional compression methods such as JPEG exhibited strong resistance to this vulnerability. 

The implications of this vulnerability are significant, especially for security-sensitive applications such as digital forensics, authentication systems, and cryptographic pipelines that rely on compressed image representations. Bitstream collisions can undermine data integrity, enable forgery, and compromise trust in systems that assume a one-to-one mapping between images and compressed outputs.

These findings highlight a critical gap in understanding the robustness and security of NIC systems and call for a more rigorous evaluation of robustness in future research and standardization efforts.

Note that since NICs have not yet been standardized or adopted, the disclosure of this study and the source code would not present ethical concerns or risks.


To mitigate this vulnerability, several potential directions can be considered. First, incorporating collision-resistant constraints during model training may help reduce the likelihood of different inputs mapping to identical latent representations. Second, introducing stochastic elements or randomized encoding processes could make it more difficult for attackers to deterministically reproduce collisions. Third, hybrid approaches that combine learned compression with traditional, more interpretable components may improve robustness. Additionally, downstream systems should avoid relying solely on compressed bitstreams for security-critical operations.
Finally, further theoretical analysis of NIC architectures may provide deeper insights into the root causes of collision behavior and guide the design of inherently more secure compression models.


\bibliography{citations}




\clearpage
\appendix

\section*{Appendix}

\section{A. Bitstream Collision Vulnerability Analysis} \label{appendixanalysis}

It is well known that an image and a slightly perturbed version of it can be compressed into the same bitstream. Similarly, bitstream collisions can occur when images are compressed at extremely low quality factors—an extreme case being compression to only a few bits. 
However, these cases do not constitute valid vulnerabilities of a compression algorithm. For the bitstream collision to be considered a valid vulnerability, two conditions must be met: (1) the compression must operate at relatively high quality factors, and (2) the colliding images must be semantically different. 

\begin{figure}[t]
\centerline{\includegraphics[width=9cm]{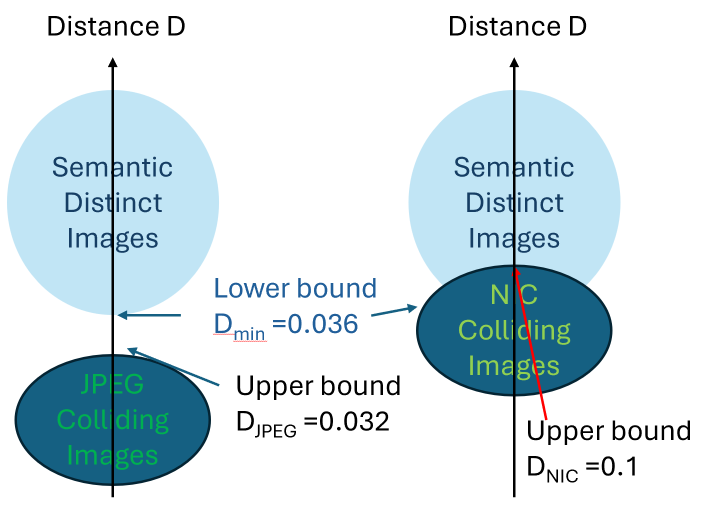}}
\caption{Illustration of bitstream collision vulnerability analysis via image pair distance estimation. Semantically distinct images have a distance lower bound $\hat{D}_{\min}=0.036$ (estimated heuristically), which is higher than the (analyzed) distance upper bound $D_{JPEG}=0.032$ but smaller than the (analyzed) distance upper bound $D_{NIC}=0.1$ of a NIC. With this, we claim the JPEG is robust while the NIC is not.}
\label{fig2analysis}
\end{figure}

The rationale of this analysis is to catch the conflict inside the second condition, specifically, between the \emph{colliding} requirement and the \emph{semantically-different} requirement. We quantify these two requirements with certain distance measure, as illustrated in Fig. \ref{fig2analysis} (left). Colliding images can be compressed to the same bitstream by a compression algorithm, which means that their mutual distance is small. This further means that there may exist some distance {\bf upper bound} among all the colliding images for this compression algorithm. On the other hand, semantically distinct images are expected to exhibit large mutual distances, and there may exist some distance {\bf lower bound} among all the semantically distinct images. The conflict leads to a critical insight: 
\begin{itemize}
    \item If two images exhibit a distance greater than the  upper bound of a compression algorithm, they cannot be colliding images under this compression algorithm;
    \item A compression algorithm characterized by a smaller upper bound is less susceptible to the bitstream collision vulnerability;
    \item If the upper bound of a compression algorithm is smaller than the lower bound of all possible semantically distinct images, the compression algorithm can be considered immune to the vulnerability. 
\end{itemize}

Therefore, as illustrated in Fig. \ref{fig2analysis},our approach is to theoretically derive the \emph{upper bound} $D_{*}$ on the distance of colliding images for a given compression algorithm, and to empirically estimate the \emph{lower bound} $\hat{D}_{\min}$ on the distance of all possible semantically distinct images. The theoretical upper bound is then compared against the empirical lower bound to determine the robustness of the compression algorithm. 

\begin{figure}[htbp]
\centerline{\includegraphics[width=9cm]{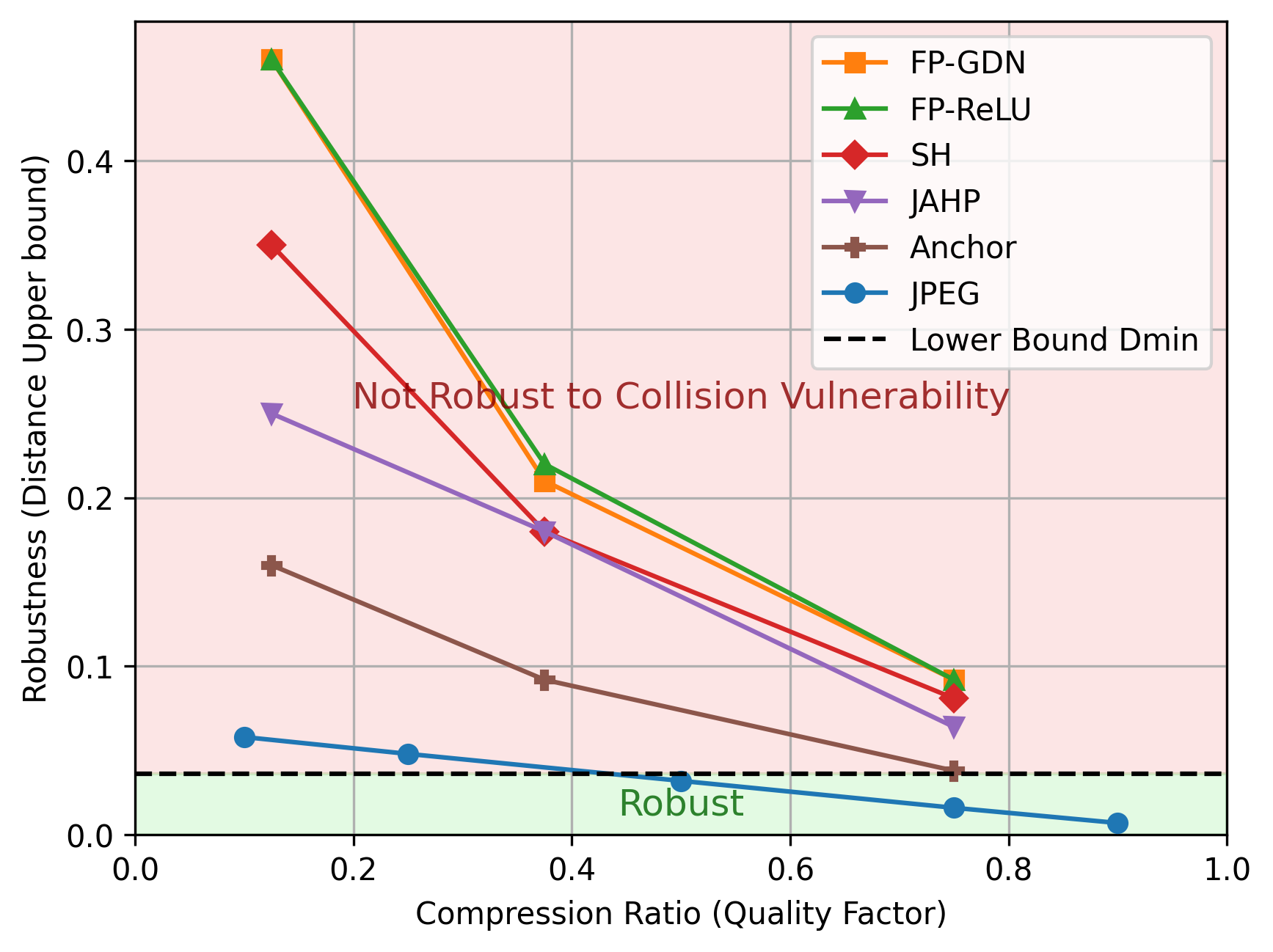}}
\caption{Robustness of JPEG and various NIC models.}
\label{fig2analysis_result}
\end{figure}

The numerical results of the robustness of JPEG and various NIC models that we derived in this appendix section is shown in Fig. 
\ref{fig2analysis_result}, based on which we summarize the main conclusion as follows:

{\bf Theorem 1.} 
{\it  (1) The JPEG compression exhibits strong robustness against the bitstream collision vulnerability; (2) Neural image compression (NIC) models, in general, lack such robustness; however, (3) the probability that two arbitrary semantically different images become collision pairs under NIC models is very small.}

\emph{Proof}. This theorem and Fig. \ref{fig2analysis_result} are proved and explained in the sequal.  \hfill{$\blacksquare$}

For ease of analysis, we adopt a per-pixel $L_2$ norm distance measure instead of the PSNR and SSIM used in the Experiment Section~\ref{experiment}. 
Specifically, the distance between two images 
$x$ and $y$
is defined as
\begin{align}
{D} = \frac{1}{\sqrt{M}} \| x-y \| = \sqrt{ \frac{1}{M} \sum_{m=1}^M (x_m - y_m)^2},   \label{distdef}
\end{align}
where $x_m$ and $y_m$ denotes the pixel values of images $x$ and $y$, respectively, and $M$ is the total number of pixels.

\subsection{JPEG Vulnerability Analysis} 
We begin our analysis with conventional compression algorithms, focusing on JPEG.
Recall the encoding functions $g_a$ or $h_a(g_a)$ (refer to the section of ``NIC Model'' \ref{nicmodel} and Fig. \ref{pipeline}). For notational simplicity, we rename them as $f$. They transform an input image $x$ to its latent representation  $z = f(x)$. The latent representation is then quantized to $z'=\lfloor z \rceil$. In JPEG, the function $f$ consists of a sequence of operations including RGB to YCrCb conversion $x_c = f_c(x)$, orthogonal transform like discrete cosine transform (DCT) $x_t = f_t(x_c)$, and element-wise division by a set of frequency-dependent quantization constants $Q$, yielding $x_q = f_q (x_t)=x_t/Q$. Thus, the complete encoding function can be expressed as $f = f_q \circ f_t \circ f_c$. 

It is well known that in the spectral domain, the coefficients of $x_t$ and $x_q$ can be approximately modeled by a distribution proportional to 
 $1/{ F}$, where ${F}$ denotes the frequency index. In the operation $x_q = f_q(x_t) = x_t/Q$, the factor $Q$ increases with frequency ${ F}$. Together with the subsequent rounding operation, JPEG compresses higher frequency contents more heavily. 

{\bf Theorem 2.} {\it In JPEG compression, if the pixel values of $x_t$ follow a $1/{F}$ distribution given by 
\begin{equation}
    p(\alpha)= \frac{1}{2\sqrt{\alpha}}, \;\; 0 \leq \alpha \leq 1,
\end{equation}
where $\alpha$ denotes the normalized frequency, and if the factor $Q$ increases linearly with frequency as follows
\begin{equation}
    Q(\alpha) = K\alpha,   
\end{equation}
where $K$ is a constant determined by the compression quality factor, 
then the per-pixel distance between colliding images is upper bounded by
\begin{equation}
    {D}_{JPEG} \leq \frac{K}{3}.   \label{bound1}
\end{equation}
}

{\it Proof}. Consider two images $x$ and $y$ whose transformed values at a frequency $\alpha$ be $f_t(\alpha; x)$ and $f_t(\alpha; y)$, respectively. Because $Q=K\alpha$ at the frequency $\alpha$, their quantized values are
\begin{equation}
z'(\alpha; x) = \left\lfloor \frac{f_t(\alpha; x)}{K\alpha} \right\rceil, \;\;\;\;  z'(\alpha; y) = \left\lfloor \frac{f_t(\alpha; y)} {K\alpha} \right\rceil,
\end{equation}
respectively. For the two images to have the same compressed bitstream, we must have $z'(\alpha; x) = z'(\alpha; y)$, which implies
\begin{equation}
    \left| \frac{f_t(\alpha; x)} {K\alpha} - \frac{f_t(\alpha; y)}{K\alpha} \right| \leq 1. 
\end{equation}
Therefore, we can get
\begin{equation}
   \left| f_t(\alpha; x) - f_t(\alpha; y) \right| \leq K \alpha.
\end{equation}
Now, since both $f_c$ and $f_t$ are orthogonal transformations (e.g., color space conversion and DCT), the per-pixel distance between images $x$ and $y$ can be expressed as
\begin{align}
    {D} &= \sqrt{ \frac{1}{M} \| x - y  \|^2} \nonumber \\
    & = \sqrt{ \frac{1}{M} \mathbb{E}\left[ \| T^{-1}f_t(x) - T^{-1} f_t(y) \|^2  \right] }   \label{eq3.40}
\end{align}
where $T^{-1}$ denotes the inverse of the combined orthogonal transformation $f_t \circ f_c$, and $f_t(x)$ and $f_t(y)$ denotes the vectors of all the transformed elements. The expectation $\mathbb{E}[\cdot]$ is applied to indicate the average over the random variable $\alpha$. Due to the property of $L_2$ norm, we have
\begin{align}
{D}_{JPEG} &
    = \mathbb{E} \left[ | f_t(\alpha; x) - f_t(\alpha; y) | \right]  \nonumber \\
    & \leq \mathbb{E}[K\alpha] \nonumber \\
    & =  \int_0^1 K \alpha p(\alpha) d\alpha \nonumber \\
    & = \frac{K}{3}.    \label{eq3.50}
\end{align}
Hence, the per-pixel distance between any two colliding images under the stated assumptions is upper bounded by  $K/3$.
The theorem is proved.  \hfill{$\blacksquare$}

However, the upper bound $K/3$ is relatively loose because the contribution of the high frequency components dominates the value of $D_{JPEG}$, i.e., the value $K/3$ comes mainly from larger $\alpha$, which can be easily seen from the integration in (\ref{eq3.50}).  Semantic content is more closely associated with low frequency components, which represent the overall structure and coarse features of an image. To obtain a more meaningful and tighter bound for analyzing collisions, we focus on the low frequency components, which are more relevant to semantic perception. Without loss of generality, we restrict the frequency range to $0 \leq \alpha \leq \frac{1}{3}$. Following the same derivation as in (\ref{eq3.50}), the per-pixel distance upper bound over this limited frequency range becomes
\begin{equation}
    {D}_{1/3} \leq \int_0^{1/3} K \alpha p(\alpha) d\alpha = \frac{K}{9\sqrt{3}}.  \label{bound2}
\end{equation}
This refined bound is significantly tighter and more appropriate for evaluating the vulnerability of bitstream collision.

Before extending the analysis to NIC, we present a numerical experiment to evaluate the derived upper bounds and assess the robustness of JPEG to bitstream collisions. 

First, to calculate numerically the upper bounds (\ref{bound1}) and (\ref{bound2}), we approximate the quality factor-dependent factor $K$ as
\begin{equation}
    K = 2(1-q) \times 128,  \label{kformula}
\end{equation}
where $q$ is the JPEG quality factor, typically ranging from $0\% < q < 100\%$. The formulation (\ref{kformula}) is a rough approximation of the standard quantization process used in JPEG, which is defined by
\begin{equation}
   {x}_q(i, j) = \left\lfloor \frac{x_t(i, j)} {\lfloor \frac{100-q}{50} \rfloor {\bf Q}(i, j)} \right\rceil,
\end{equation}
with the quantization matrices ${\bf Q}$ as
\begin{align}
   {\bf Q_Y} &= \left[ \begin{array}{cccccccc}  
       16 & 11 & 10 & 16 & 24 & 40 & 51 & 61 \\
       12 & 12 & 14 & 19 & 26 & 58 & 60 & 55 \\
       14 & 13 & 16 & 24 & 40 & 57 & 69 &  56 \\
        14 & 17 & 22 & 29 & 51 & 87 & 80 & 62 \\
        18 & 22 & 37 & 56 & 68 & 109 & 103 & 77 \\
        24 & 35 & 55 & 64 & 81 & 104 & 113 & 92  \\
        49 & 64 & 78 & 87 & 103 & 121 & 120 & 101 \\
        72 & 92 & 95 & 98 & 112 & 100 & 103 & 99
   \end{array}\right],  \nonumber \\
   {\bf Q_C} &= \left[ \begin{array}{cccccccc} 
    17 & 18 & 24 & 47 & 99 & 99 & 99 & 99  \\
    18 & 21 & 26 & 66 & 99 & 99 & 99 & 99  \\
    24 & 26 & 56 & 99 & 99 & 99 & 99 & 99  \\
    47 & 66 & 99 & 99 & 99 & 99 & 99 & 99  \\
    99 & 99 & 99 & 99 & 99 & 99 & 99 & 99  \\
    99 & 99 & 99 & 99 & 99 & 99 & 99 & 99  \\
    99 & 99 & 99 & 99 & 99 & 99 & 99 & 99  \\
    99 & 99 & 99 & 99 & 99 & 99 & 99 & 99
   \end{array}\right]
\end{align}
where the quantization matrix ${\bf Q}_Y$ is for the brightness channel Y, while ${\bf Q}_C$ is used
in the other two channels Cb and Cr. For example, and as two extreme cases, the quality factor $q=0\%$ means $K=256$ and no compressed bits output, while the quality factor $q=100\%$ means $K=0$ and no compression at all. 

\begin{table*}[t] 
    \centering
    \begin{tabular}{|c|c|c|c|c|c|} \hline
     JPEG QF $q$ & 10\% & 25\% & 50\% & 75\% & 90\% \\ \hline 
     $K/256$ & 0.90 & 0.75 & 0.50 & 0.25 & 0.10 \\ \hline
     Upper Bound of ${D}_{JPEG}/256$ & 0.3 & 0.25 & 0.17 & 0.083 & 0.033 \\ \hline 
     Upper Bound of $\mathbf{{D}_{1/3} / 256}$ & {\bf 0.058} & {\bf 0.048} & {\bf 0.032} & {\bf 0.016} & {\bf 0.007} \\ \hline
    \end{tabular}
    \caption{Theoretical upper bounds $D_{JPEG}$ and $D_{1/3}$ on the average per-pixel distance between colliding images under JPEG compression. If two images can be JPEG compressed to an identical bitstream, their average per-pixel distance must be less than the upper bound values in the table.}
    \label{tab:jpegdistance}
\end{table*}

The numerical values of $K$ and upper bounds ${ D}_{JPEG}$ and ${D}_{1/3}$ are presented in Table \ref{tab:jpegdistance} with respect to various $q$. The values are normalized by 256 because the input pixel values as well as transformed spectral values in JPEG are defined over the interval $[0, 256)$.  

Second, to evaluate the robustness of JPEG, we need to compare the theoretical upper bounds presented in Table~\ref{tab:jpegdistance} with the lower bound of semantically different images. The lower bound may be estimated from the minimum distance observed between all possible semantically different real images. Unfortunately, since neither the concept of ``real'' image nor that of ``semantically different'' can be rigorously defined in quantitative terms, deriving the minimum distance analytically is infeasible. As a practical alternative, we estimate it empirically using two large and diverse datasets: the CelebA training set, containing 162,771 images, and the ImageNet validation set, containing 50,000 images. Semantically different images are simply images belonging to different classes.
We compute the per-pixel $L_2$
distances exhaustively for all possible image pairs with different class labels. 

From this exhaustive comparison, we obtain the \emph{minimum observed per-pixel distance between semantically different images} as
\begin{equation}
 \hat{D}_{\min} =0.036,    \label{dmin}
\end{equation}
which can serve as the lower bound on the distance of semantically different images.
In other words, for any image selected from one class and another selected from a different class, their distance is no less than 0.036.
In addition, 99.999\% of image pairs from the CelebA and ImageNet datasets exhibit per-pixel distances greater than 0.11, which means
\begin{equation}
    \mathbb{P}[\hat{D}<0.11] = 10^{-5},  \label{dprob}
\end{equation}
where $\hat{D}$ is the calculated distance for a pair of semantically different image samples, and $\mathbb{P}[\cdot]$ denotes probability.
Given the size and diversity of the datasets used, we expect these empirical values to generalize well.

If $D_{1/3}/256 < \hat{D}_{\min}$, then JPEG is immune to collision.  
Since the estimated minimum distance $\hat{D}_{\min}=0.036$ exceeds the theoretical upper bound ${D}_{1/3}/256=0.032$ in Table \ref{tab:jpegdistance}, we conclude that bitstream collisions between semantically different images do not occur when using JPEG compression with a quality factor of at least 50\%.  Furthermore, since the distance 0.11 in (\ref{dprob}) is well above the upper bounds $D_{1/3}/256$ in Table~\ref{tab:jpegdistance},  even for very low quality factors, the majority of the images pairs are collision-free under typical JPEG compression settings.

{\it In summary, based on this analysis, we argue that JPEG is strongly robust to the bitstream collision vulnerability, which is the first statement in Theorem 1}. When JPEG operates at non-extreme quality factors, bitstream collisions between semantically distinct images do not occur. This robustness is attributable to the small upper bounds on per-pixel distances between colliding images, as theoretically derived. Our conclusion is further supported by the experimental findings in the Experiment Section~\ref{experiment}, where no collisions were observed even when targeted perturbations were applied to induce them.

\begin{table*}[t]
    \centering
\begin{tabular}{|c||c|c||c|c||c|c|}\hline
    & \multicolumn{2}{|c||}{Low Quality ($q=1$)}& \multicolumn{2}{|c||}{Mid Quality ($q=3$)} & \multicolumn{2}{|c|} {High Quality ({$q=6$})} \\\hline
    NIC Model & $C$ & $\mathbf{D_{NIC}}$ & $C$ &  $\mathbf{D_{NIC}}$ & $C$ & $\mathbf{D_{NIC}}$ \\ \hline
  FP-GDN & 0.80  & {\bf 0.46} & 0.37  & {\bf 0.21}  & 0.16 & {\bf 0.092}  \\
  FP-ReLU  & 0.80  & {\bf 0.46} & 0.38 & {\bf 0.22} & 0.16 & {\bf 0.092}      \\
  SH & 0.61  & {\bf 0.35} & 0.31 & {\bf 0.18} & 0.14  & {\bf 0.081}  \\
  JAHP & 0.44  & {\bf 0.25} & 0.22 & {\bf 0.13} & 0.11 & {\bf 0.064} \\
  Anchor & 0.28  & {\bf 0.16}  & 0.16 & {\bf 0.092} & 0.066 & {\bf 0.038}  \\
     \hline

    \end{tabular}
    \caption{Upper bounds $D_{NIC}$ on the per-pixel distance between colliding images and the corresponding contraction factors $C$ for various NIC models working with various quality factors $q$. If two images are compressed to an identical bitstream by a given NIC model at a quality factor $q$, their per-pixel distance must be less than the corresponding upper bound value $D_{NIC}$ .}
    \label{tab:nicdistance}
\end{table*}

\subsection{NICs Vulnerability Analysis}

Next, we extend the vulnerability analysis to NICs. In NICs, deep neural networks implement the encoding function $z=f(x)$ in an end-to-end manner. Unlike JPEG, NICs do not employ explicit, hand-crafted quantization constants $Q$. Moreover, the statistical distribution of the latent representation
$z$ is generally unknown. It is also unclear whether the values of
$z$ exhibit any structured patterns, such as frequency-based or semantic regularities, as in traditional transform-based codecs.

To derive upper bounds on the distance between colliding images for NICs, we introduce the following constant
\begin{equation}
   C = \max_{x, y} \frac{ \frac{1}{\sqrt{M}}\|x-y\| } {\frac{1}{\sqrt{N}}\| f(x) - f(y) \|},
   \label{eq3.90}
\end{equation}
which we refer to as the {\it contraction constant}. This constant quantifies how much the NIC model
$f$ contracts the input space, i.e., how it reduces the per-pixel distance between input images
$x$ and $y$ in the latent space. Here,
$M$ and
$N$ denote the total number of input pixels and latent elements, respectively.

The constant
$C$ can be seen as a generalization of the quality-dependent compression factor
$K$ used in JPEG. In fact, one can readily see that, for JPEG, this contraction constant corresponds to
$C=K/256$, where the normalization factor 256 accounts for the pixel value range $[0, 255]$ in JPEG. In contrast, NIC input images are typically normalized to the range $[0, 1]$, which is reflected in the definition of $C$.

{\bf Theorem 3}. {\it Assume that the elements of the NIC latent representation $z=f(x)$ are independent and identically distributed ({\it i.i.d.}). Then, the average per-pixel distance $D_{NIC}$ between any pair of colliding images under the NIC model is upper bounded by
\begin{equation}
{D}_{NIC} \leq \frac{1}{\sqrt{3}} C,  \label{bound4}
\end{equation}
where $C$ is the contraction constant defined in (\ref{eq3.90}).
}

{\it Proof}. For two colliding images $x$ and $y$, the definition (\ref{eq3.90}) implies the following relationship
\begin{equation}
    \frac{1}{\sqrt{M}} \| x - y \| \leq C \frac{1}{\sqrt{N}}\| f(x) - f(y) \|.
\end{equation}
Thus, the per-pixel distance can be bounded as follows
\begin{align}
   {D}_{NIC} & \leq C \frac{1}{\sqrt{N}} \| f(x) - f(y) \| \nonumber \\
   & = C \sqrt{ \frac{1}{N}\sum_{n=1}^N  (z_{x, n}-z_{y, n})^2} \nonumber \\
   & = C\sqrt{ \mathbb{E}\left[ (z_{x, n} - z_{y, n} )^2 \right]},
\end{align}
where $z_{x, n}$ and $z_{y, n}$ are the $n$-th component of the latent representation $z$ corresponding to the inputs $x$ and $y$, respectively. Let $u_n = |z_{x, n}-z_{y,n}|$. Since $x$ and $y$ are colliding images, the rounded values of $z_{x, n}$ and $z_{y, n}$ are identical, implying $|z_{x, n} - z_{y, n}| \leq 1$. Under the {\it i.i.d.} assumption, $u_n$ can be modeled as a uniform random variable distributed in the range $[0, 1]$, i.e., $u_n \sim {\cal U}[0, 1]$. It is then easy to find
\begin{align}
  {D}_{NIC} &\leq C \sqrt{ \mathbb{E}\left[ u_n^2 \right]}   = \frac{1}{\sqrt{3}}C.
\end{align}
This completes the proof.  \hfill{$\blacksquare$}

{\bf Theorem 4.} {\it In contrast to conventional deep model robustness, which benefits from a small Lipschitz constant, a large Lipschitz constant can enhance robustness against bitstream collision in NICs.}

{\it Proof}. Let $f$ be a deep model that is Lipschitz continuous \cite{fazlyab2019efficient} with Lipschitz constant $L$, i.e.
$\| f(x) - f(y)\| \leq L \| x - y \|$. Consider two colliding images $x$ and $y$. Following (\ref{distdef}), their distance can be calculated as follows
\begin{align}
   {D} &= \frac{1}{\sqrt{M}}\| x - y \| \nonumber \\
  & \geq \frac{1}{L\sqrt{M}} \| f(x) - f(y) \|  \nonumber \\
  &= \frac{1}{L\sqrt{M}} \| z_{x} - z_{y} \|.  \label{eq3.80}
\end{align}
This inequality shows that the lower bound on the distance between colliding images decreases as the Lipschitz constant $L$ increases. Therefore, unlike traditional robustness analysis, where small Lipschitz constants are desirable to ensure stability to small perturbation, a larger Lipschitz constant can help prevent semantically different images from being compressed to the same latent representation. This, in turn, enhances robustness against bitstream collisions.
\hfill{$\blacksquare$}

Next, we present numerical results to evaluate the theoretical upper bounds and the robustness of several representative NIC models to bitstream collisions. To calculate the contraction factor $C$ defined in (\ref{eq3.90}), we still used all the images from the CelebA training dataset and the ImageNet validation dataset. For each pair of images $x$ and $y$ belonging to different classes, we computed their corresponding latent representations $f(x)$ and $f(y)$ using each NIC model $f$ at various quality factors $q$. We then calculated the contraction factor value for each image pair according to (\ref{eq3.90}). Among all the resulting contraction factor values, we recorded the maximum value as the estimated $C$ for the model $f$ at the given quality factor $q$.

Given the size and diversity of the datasets, we consider these maximum values to be reliable approximations of the true contraction constant for each model. We did not apply gradient-based optimization to directly maximize
$C$, as such approaches cannot guarantee that both
$x$ and
$y$ remain valid, high-quality, and semantically distinct images. Without such guarantees, the estimation of
$C$ becomes ill-posed and uninformative. For instance, in degenerate cases such as
$y=x+\epsilon$, where
$\epsilon$ is an arbitrarily small perturbation, it is possible for
$f(y)=f(x)$, resulting in
$C=\infty$, which is useless because $x$ and $y$ are not semantically different in this case.

The contraction constants $C$ and the corresponding upper bounds $D_{NIC}$, computed from the CelebA and ImageNet datasets, are summarized in Table~\ref{tab:nicdistance}. We can readily assess the robustness of NICs by comparing these theoretical $D_{NIC}$ values with the practical images' $\hat{D}$ values shown in (\ref{dmin}) and (\ref{dprob}).

{\it If $D_{NIC} > \hat{D}_{\min}$, then the NIC suffers from the collision vulnerability. } 
The most significant observation is that all evaluated upper bounds of $D_{NIC}$
exceed the empirically determined minimum distance
$\hat{D}_{\min} =0.036$, which is also clearly shown in Fig. \ref{fig2analysis_result}. \emph{This indicates that all the tested NIC models suffer from the bitstream collision vulnerability, which thus proves the second statement of Theorem 1}. This stands in contrast to JPEG, for which the upper bound $D_{1/3}/256$ was shown to be sufficiently small to support a collision-free guarantee at reasonable quality settings.

While collision exists theoretically, it may not be easy to find. According to \eqref{dprob}, only $10^{-5}$ of all image pairs across the two datasets exhibit a per-pixel distance less than 0.11. In other words, 99.999\% of the pairs have distance $\hat{D}$ that satisfies $D_{NIC} < \hat{D}$, and therefore cannot collide under many NIC models.
Such a high probability suggests that it is difficult to find semantically distinct images that collide in their compressed bitstreams. The observation is summarized as follows:

\emph{Collision images exist theoretically, but the probability for semantically different images to become colliding images is very small, which proves the last statement of Theorem 1.}

\subsection{Switch from Whole Image to Small Patch}

Is there a way to increase the probability of collision images so as to make it easy to generate them? For this, we need to realize that the critical parameter, i.e., the {\bf lower bound} $\hat{D}_{\min} = 0.036$, was computed from semantically different images using {\bf all pixels}. However, this lower bound can be significantly smaller for images that differ only in small localized patches rather than across the entire image. Since a smaller $\hat{D}_{\min}$ implies greater vulnerability to collisions, it may become substantially easier to construct collision examples by modifying only a few patches. 

For example, if just working on a patch of 0.1 width by 0.1 height of the full image, \eqref{dprob} becomes
$\mathbb{P}[\hat{D}<0.011] = 10^{-5}$. We see that in the Table \ref{tab:nicdistance}, all $D_{NIC} > 0.011$. So it is very likely to find collision images. 

This observation motivates the development of patch-based attack algorithms in this paper.



\newpage

\section{B. Sample Images of Patch Masking Attacks} \label{app:masking_image1}

First, Table \ref{tab:patch_mask_tabel1_full} shows the complete experiment data with both the average values and standard deviation values, which completes Table \ref{tab:patch_mask_tabel1}.

\begin{figure*}[h]

\centerline{ \includegraphics[width=12cm]{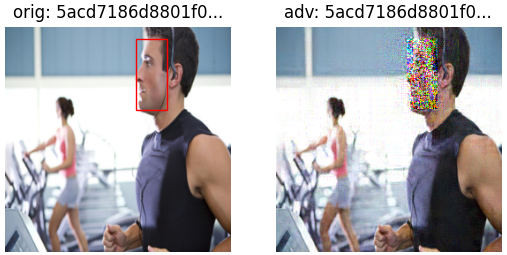}} 
\centerline{\includegraphics[width=12cm]{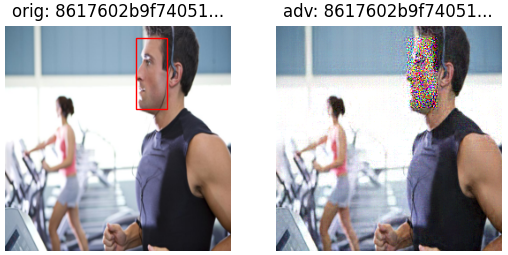}} 
\centerline{\includegraphics[width=12cm]{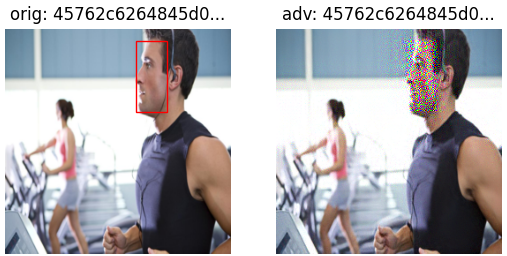}
}
\caption{Sample images of patch masking attacks to the FP-GDN model over the Wilderface dataset. The three rows from top to bottom are corresponding to QF=1,3,6, respectively.}
\label{fig:mask_image_sample2}
\end{figure*}

\begin{figure*}[h]
\centerline{ \includegraphics[width=12cm]{imgs/mask_mbt1_1s.png}} 
\centerline{\includegraphics[width=12cm]{imgs/mask_mbt3_1s.png}} 
\centerline{\includegraphics[width=12cm]{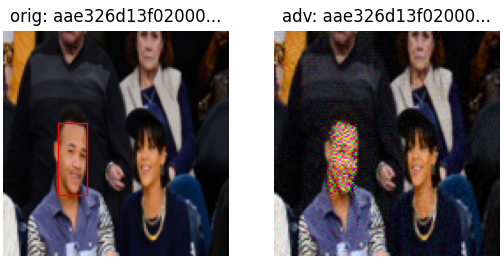}
}
\caption{Sample images of patch masking attacks to the JAHP model over the Wilderface dataset. The three rows are corresponding to QF=1,3,6, respectively.}
\label{fig:mask_image_sample3}
\end{figure*}

Fig. \ref{fig:mask_image_sample2} and Fig. \ref{fig:mask_image_sample3} present the results of the patch masking attack on images from the WiderFace dataset. In each case, the patch highlighted by the red rectangle in the original image is effectively masked through scrambling, while the modified image is still compressed into the same bitstream as the original. As a result, the face within the masked region is no longer recognizable. The attack is consistently successful across all three compression quality factors, QF$=1, 3, 6$. Fig. \ref{fig:mask_image_sample2} corresponds to the FP-GDN model, whereas Fig. \ref{fig:mask_image_sample3} corresponds to the JAHP model.

\begin{figure*}[h]
\centerline{ \includegraphics[width=12cm]{imgs/mask_jpeg1_1s.png}} 
\centerline{\includegraphics[width=12cm]{imgs/mask_jpeg3_1s.png}}
\centerline{\includegraphics[width=12cm]{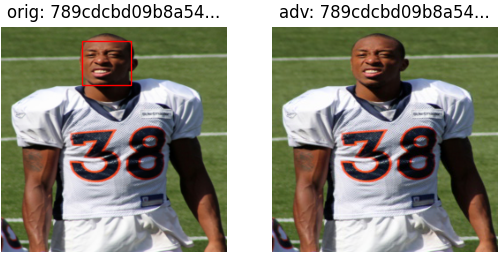}}
\caption{Sample images of patch masking attacks to the JPEG model over the Wilderface dataset. The three rows are corresponding to quality factor Q=5, 50, 95, respectively.}
\label{fig:mask_image_sample4}
\end{figure*}

In contrast, Fig. \ref{fig:mask_image_sample4} shows that the same attack is ineffective against the JPEG model. The face patch is not successfully masked; instead, only slight noise is introduced. This is because the constraint of preserving the exact compressed bitstream limits the magnitude of allowable perturbations. Such minor perturbations are insufficient to meaningfully alter or obscure the facial content within the patch.

\begin{table*}[t]
\centering
\begin{tabular}{|c|c||c|c||c|c|}
\hline
QF & Model & Patch PSNR& Image PSNR & Patch SSIM& Image SSIM\\
\hline

& FP-GDN& 6.16 $\pm$ 0.93& 18.93 $\pm$ 7.55& 0.23 $\pm$ 0.02& 0.64 $\pm$ 0.18\\
 & FP-ReLU& 6.21 $\pm$ 0.82&  19.01 $\pm$ 7.38& 0.23 $\pm$ 0.06& 0.64 $\pm$ 0.17\\
1& SH      & 6.78 $\pm$ 0.51 &  20.41 $\pm$ 8.32& 0.10 $\pm$ 0.01& 0.52 $\pm$ 0.30\\
& JAHP   & 6.84 $\pm$ 0.87&  19.57 $\pm$ 6.58& 0.15 $\pm$ 0.03&  0.59 $\pm$ 0.19\\
 & Anchor & 7.05 $\pm$ 0.92&  20.94 $\pm$ 7.82& 0.18 $\pm$ 0.01& 0.62 $\pm$ 0.13\\
 & ELIC& 5.96 $\pm$ 0.86& 17.26 $\pm$ 5.86& 0.16 $\pm$ 0.01& 0.39 $\pm$ 0.16\\
 & TCM & 7.48 $\pm$ 0.79 & 20.35 $\pm$ 7.12 & 0.21 $\pm$ 0.03 & 0.57 $\pm$ 0.19 \\
 & DCAE & 8.52 $\pm$ 0.75 & 19.36 $\pm$ 6.28 & 0.20 $\pm$ 0.05 & 0.67 $\pm$ 0.28 \\
& {\bf JPEG(5)} & {\bf 26.86 $\pm$ 0.73} & {\bf 27.83 $\pm$ 8.08} &  {\bf 0.86 $\pm$ 0.18}  & {\bf 0.93 $\pm$ 0.02}  \\
\hline

& FP-GDN& 6.17 $\pm$ 0.88& 18.88 $\pm$ 6.67&0.55 $\pm$ 0.01&  0.70 $\pm$ 0.19\\
 & FP-ReLU& 6.18 $\pm$ 0.89&  18.92 $\pm$ 6.63& 0.55 $\pm$ 0.01& 0.70 $\pm$ 0.17\\
3& SH      & 12.37 $\pm$ 5.16&  23.44 $\pm$ 3.49& 0.20 $\pm$ 0.01& 0.62 $\pm$ 0.29\\
& JAHP   & 7.17 $\pm$ 0.83&  20.48 $\pm$ 8.22& 0.13 $\pm$ 0.05& 0.62 $\pm$ 0.30\\
 & Anchor & 7.00 $\pm$ 0.92&  22.76 $\pm$ 6.39& 0.19 $\pm$ 0.02& 0.67 $\pm$ 0.10\\
 & ELIC& 5.96 $\pm$ 0.86& 18.99 $\pm$ 4.32& 0.17 $\pm$ 0.02& 0.39 $\pm$ 0.16\\
& TCM & 8.85 $\pm$ 0.88 & 20.32 $\pm$ 6.15 & 0.28 $\pm$ 0.02 & 0.61 $\pm$ 0.22 \\
 & DCAE & 9.42 $\pm$ 0.85 & 22.45 $\pm$ 5.78 & 0.34 $\pm$ 0.03 & 0.58 $\pm$ 0.18 \\

& {\bf JPEG(50)} & {\bf 25.26 $\pm$ 7.70} & {\bf 25.88 $\pm$ 0.93}  &  {\bf 0.78 $\pm$ 0.14} & {\bf 0.86 $\pm$ 0.22} \\
\hline

& FP-GDN& 8.89 $\pm$ 2.43& 24.30 $\pm$ 0.01& 0.47 $\pm$ 0.05& 0.85 $\pm$ 0.09\\
 & FP-ReLU& 8.89 $\pm$ 2.39&  24.30 $\pm$ 0.00& 0.47 $\pm$ 0.04& 0.85 $\pm$ 0.09\\
6& SH      & 17.81 $\pm$ 6.23 &  32.17 $\pm$ 2.67& 0.56 $\pm$ 0.13& 0.76 $\pm$ 0.25\\
 & JAHP   & 16.61 $\pm$ 0.00& 27.51 $\pm$ 2.56& 0.20 $\pm$ 0.24&  0.74 $\pm$ 0.00\\
& Anchor & 6.97 $\pm$ 0.83&  23.55 $\pm$ 5.28&0.13 $\pm$ 0.01&  0.70 $\pm$ 0.24\\
 & ELIC& 6.27 $\pm$ 0.73& 22.56 $\pm$ 4.93& 0.16 $\pm$ 0.08& 0.68 $\pm$ 0.12\\
 & TCM & 12.42 $\pm$ 2.15 & 27.68 $\pm$ 3.12 & 0.35 $\pm$ 0.09 & 0.77 $\pm$ 0.15 \\
 & DCAE & 10.14 $\pm$ 1.86 & 25.95 $\pm$ 2.45 & 0.38 $\pm$ 0.06 & 0.83 $\pm$ 0.11 \\

& {\bf JPEG(95)} & {\bf 31.04 $\pm$ 2.11} & {\bf 31.41 $\pm$ 1.07} & {\bf 0.95 $\pm$ 0.05} & {\bf 0.96 $\pm$ 0.06} \\
\hline

\hline

\end{tabular}
\caption{Patch masking attack results under different quality factors (QF). This table completes Table \ref{tab:patch_mask_tabel1} with standard deviation data.}
\label{tab:patch_mask_tabel1_full}
\end{table*}

\subsection{Additional Patch Masking Results on CelebA}
\label{app:celeba_masking}

We evaluated patch masking on CelebA across codecs and quality
settings. For each setting, we report the mean bitrate of the original
images in bits per pixel (bpp), the exact collision rate, and the
attack success rate (ASR). An exact collision requires equality of
all encoded streams. An attack success also requires patch PSNR
$\leq 20$~dB, patch SSIM $\leq 0.2$, whole-image PSNR $\geq 21$~dB,
and whole-image SSIM $\geq 0.5$. Both rates use all attempted trials
at the corresponding setting as the denominator. These thresholds
define an exploratory numerical criterion for masking. Table~\ref{tab:celeba_masking_rates} 
gives the measured bitrates for comparison across codecs.

\begin{table}[t]
\centering
\small
\setlength{\tabcolsep}{4pt}
\caption{Exact collision rate and attack success rate on CelebA by
codec and quality setting. Mean bitrate is measured on the original
images.}
\label{tab:celeba_masking_rates}
\begin{tabular}{lrrrr}
\toprule
Codec & QF & Mean bpp & Exact collision rate & ASR \\
\midrule
JPEG   &  1 & 0.0966 &  90\% &  0\% \\
JPEG   &  2 & 0.1850 &  56\% &  0\% \\
JPEG   & 11 & 0.5592 &   0\% &  0\% \\
FP-GDN &  1 & 0.1045 & 100\% & 86\% \\
FP-GDN &  3 & 0.2050 & 100\% & 98\% \\
FP-GDN &  6 & 0.5648 &  98\% & 92\% \\
SH     &  1 & 0.0961 &  94\% & 66\% \\
SH     &  3 & 0.1782 &  44\% & 22\% \\
SH     &  6 & 0.4617 &   0\% &  0\% \\
\bottomrule
\end{tabular}
\end{table}

Table~\ref{tab:celeba_masking_visual} summarizes visual differences
between the original and modified inputs before decoding and 8-bit
rounding. We evaluate the $16 \times 16$ patch and the full
$256 \times 256$ image, including the patch. We compute PSNR in dB
from pooled squared error and report arithmetic means for single-scale
SSIM, LPIPS \cite{zhang2018unreasonable}, and DISTS \cite{ding2020image}.
For patch LPIPS and DISTS, we enlarge the patches to $64 \times 64$
before scoring.

The visual summaries include evaluated exact-collision candidates
before ASR filtering. JPEG uses candidates from the original trials.
FP-GDN and SH use candidates from a separate replay. For example, SH
at QF~3 produced 22 exact collisions in the original trials and had
21 candidates available for visual evaluation.

\begin{table*}[t]
\centering
\small
\setlength{\tabcolsep}{4pt}
\caption{Visual metrics on evaluated collision candidates.
Dashes indicate settings with zero evaluated candidates.}
\label{tab:celeba_masking_visual}
\begin{tabular}{lr*{8}{r}}
\toprule
& & \multicolumn{4}{c}{Patch} & \multicolumn{4}{c}{Whole image} \\
\cmidrule(lr){3-6}\cmidrule(lr){7-10}
Codec & QF & PSNR & SSIM & LPIPS & DISTS
            & PSNR & SSIM & LPIPS & DISTS \\
\midrule
JPEG   &  1 & 27.95 & 0.9555 & 0.0237 & 0.0409
            & 33.92 & 0.9713 & 0.0274 & 0.0338 \\
JPEG   &  2 & 48.86 & 0.9936 & 0.0007 & 0.0163
            & 49.34 & 0.9960 & 0.0010 & 0.0060 \\
JPEG   & 11 & --- & --- & --- & --- & --- & --- & --- & --- \\
FP-GDN &  1 &  7.88 & 0.0336 & 0.7598 & 0.5013
            & 24.59 & 0.7941 & 0.1467 & 0.1714 \\
FP-GDN &  3 &  7.88 & 0.0277 & 0.7748 & 0.5147
            & 25.72 & 0.8500 & 0.1189 & 0.1365 \\
FP-GDN &  6 &  8.99 & 0.0624 & 0.7283 & 0.4811
            & 27.45 & 0.9106 & 0.0467 & 0.0833 \\
SH     &  1 &  7.72 & 0.1006 & 0.7178 & 0.4676
            & 22.13 & 0.6244 & 0.3142 & 0.2385 \\
SH     &  3 &  7.78 & 0.1951 & 0.6350 & 0.4201
            & 24.76 & 0.6418 & 0.2284 & 0.2216 \\
SH     &  6 & --- & --- & --- & --- & --- & --- & --- & --- \\
\bottomrule
\end{tabular}
\end{table*}

JPEG produced exact collisions in 90\% of trials at QF~1 and 56\%
at QF~2. At both settings, the ASR was 0\%. Under the same criterion,
FP-GDN reached 86--98\% ASR across its three settings, and SH reached
0--66\%. Across all four visual metrics, the evaluated neural-codec
candidates showed larger patch differences than the evaluated JPEG
candidates.

\clearpage

\section{C. Sample Images of Patch Swapping Attacks} \label{app:swap_image1}

\begin{figure*}[h]
\centerline{ \includegraphics[width=12cm]{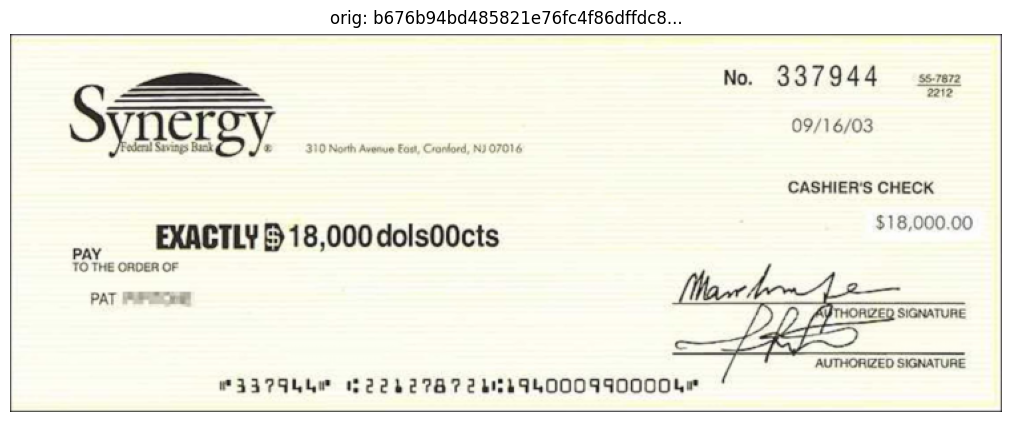}} 
\centerline{\includegraphics[width=12cm]{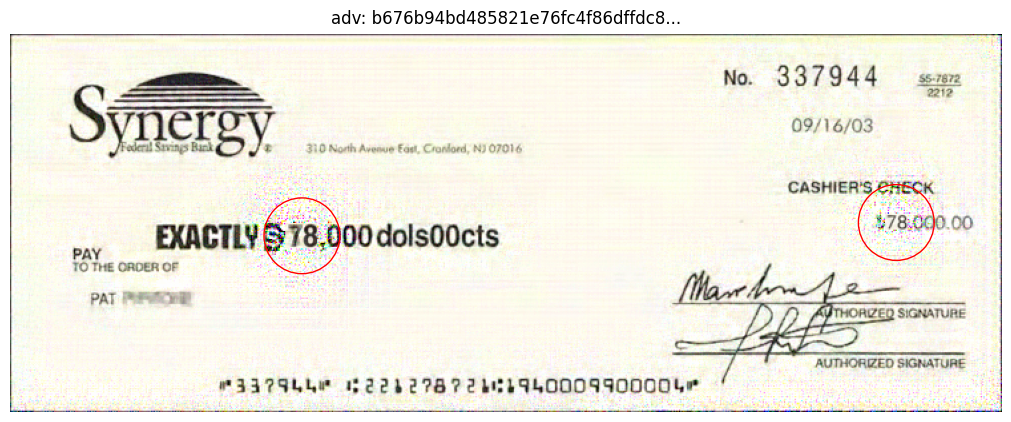}} 
\caption{Sample images of patch swapping attacks to the FP-GDN model over the BCSD dataset. QF=1.}
\label{fig:swap_image_sample2}
\end{figure*}

\begin{figure*}[h]
\centerline{ \includegraphics[width=12cm]{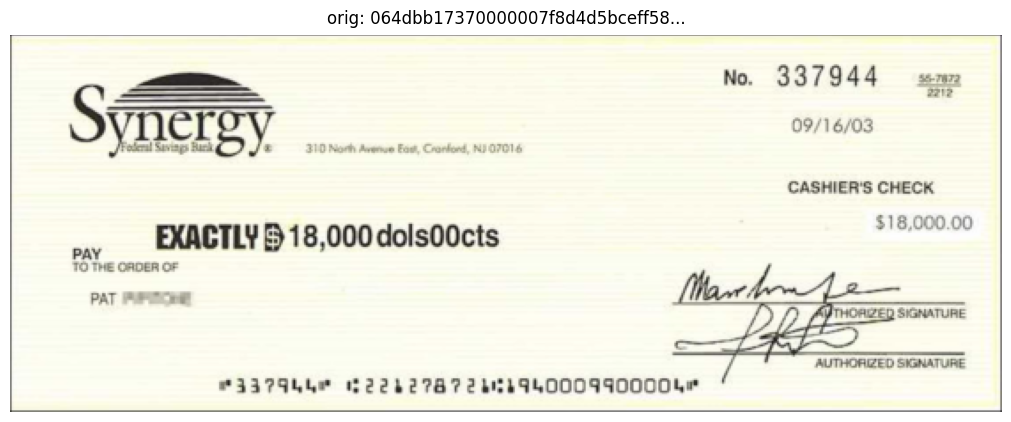}} 
\centerline{\includegraphics[width=12cm]{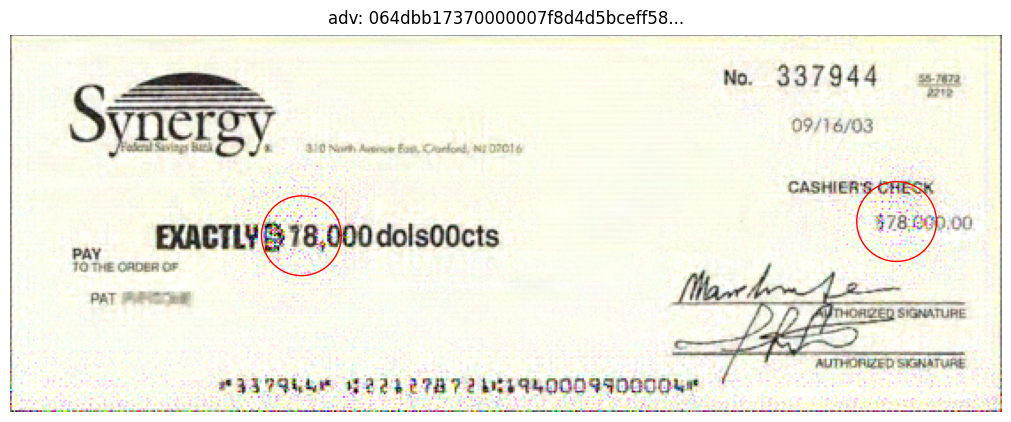}} 
\caption{Sample images of patch swapping attacks to the FP-GDN model over the BCSD dataset. QF=3.}
\label{fig:swap_image_sample3}
\end{figure*}

\begin{figure*}[h]
\centerline{ \includegraphics[width=12cm]{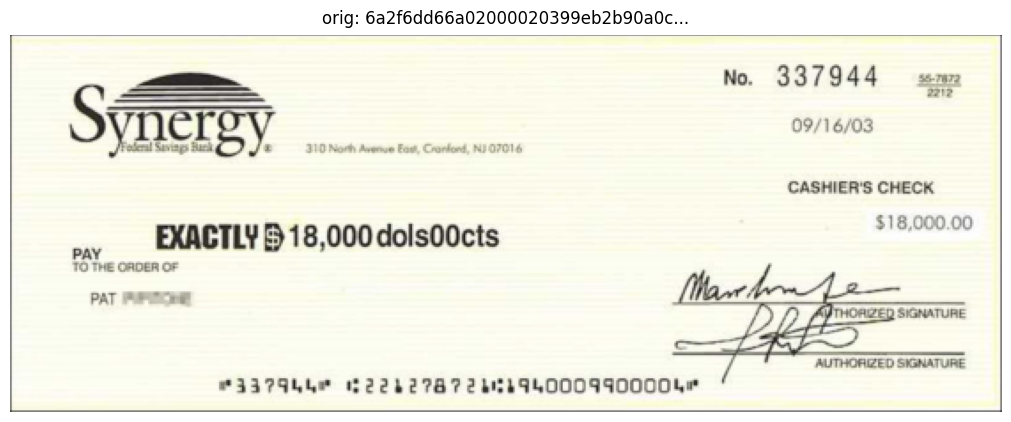}} 
\centerline{\includegraphics[width=12cm]{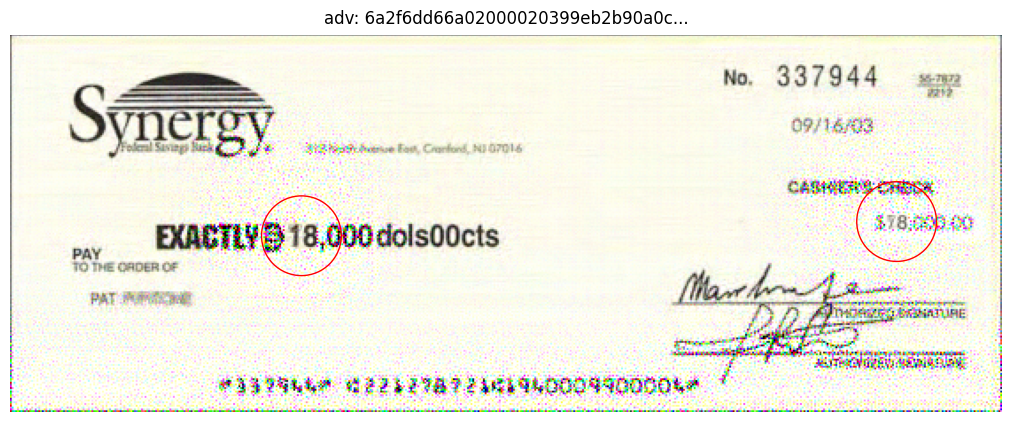}} 
\caption{Sample images of patch swapping attacks to the FP-GDN model over the BCSD dataset. QF=5.}
\label{fig:swap_image_sample4}
\end{figure*}

Fig. \ref{fig:swap_image_sample2}, Fig. \ref{fig:swap_image_sample3}, and Fig. \ref{fig:swap_image_sample4} illustrate the results of the patch swapping attack on images from the BCSD dataset. In each example, the region highlighted by the red circle is replaced with a target patch generated using online AI tools. Despite this localized modification, the adversarial image is compressed into the same bitstream as the original image. As a result, the monetary amount shown on the check is altered from its original value while remaining bitstream-identical. 

The attack is consistently successful across all three compression quality factors, QF$=1, 3, 5$, for the FP-GDN model.

\begin{figure*}[htbp]
\centerline{\includegraphics[width=15cm]{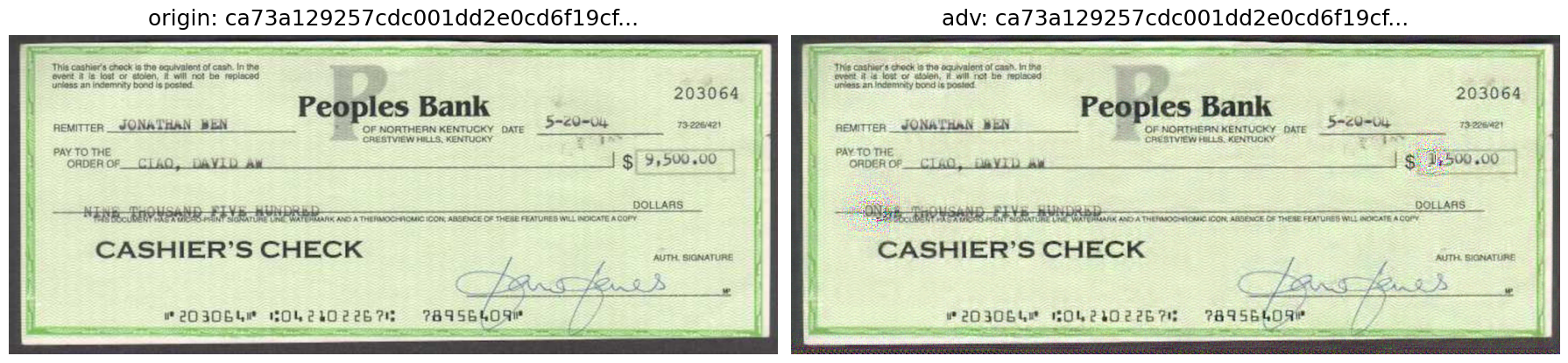}}
\centerline{BCSD}
\centerline{\includegraphics[width=7cm]{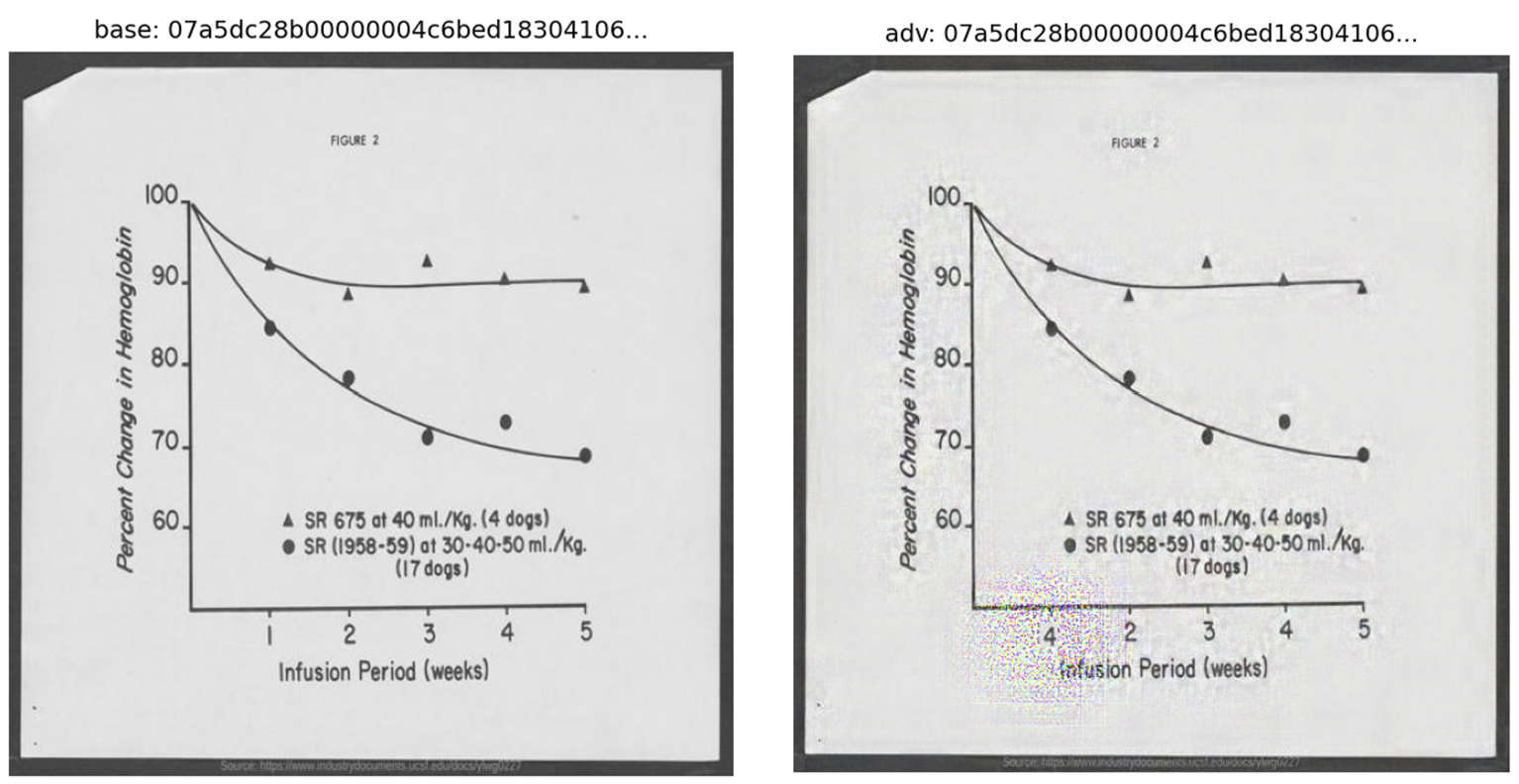} \hspace{0.5cm} \includegraphics[width=7cm]{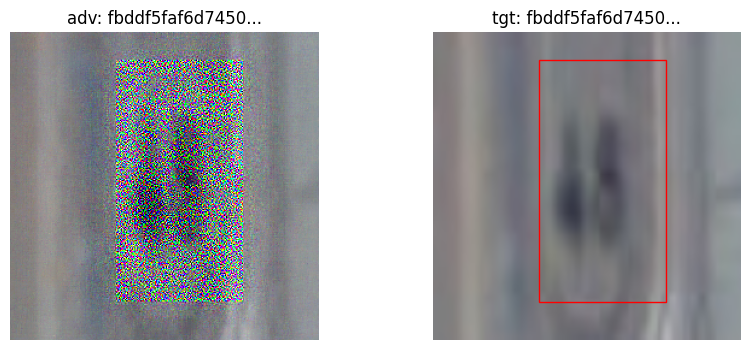}}
\centerline{DocVQA  \hspace{6cm} SVHN}
\centerline{
\includegraphics[width=7cm]{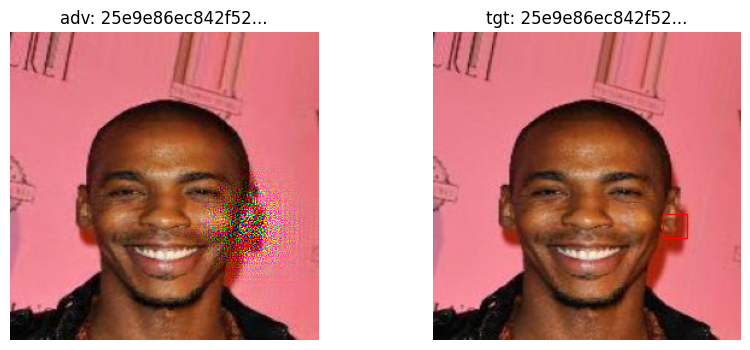} \hspace{0.5cm} \includegraphics[width=7cm]{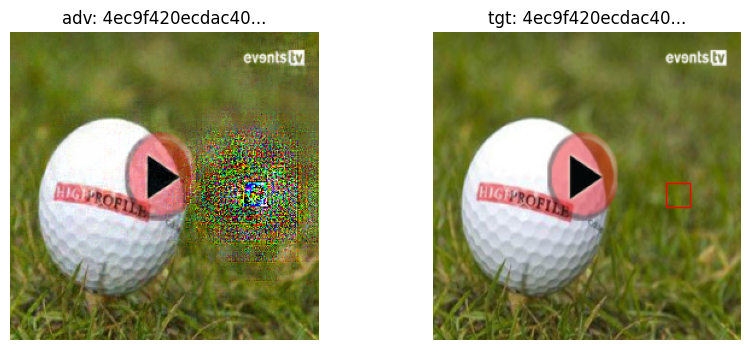}}
\centerline{CelebA   \hspace{6cm} ImageNet}

\caption{An extra sample of collision images generated through either patch masking or patch swapping, randomly drew from the BCSD, DocVQA, SVHN, CelebA, and ImageNet datasets.}
\label{fig:more_collision_images}
\end{figure*}

Since most of the samples presented thus far are images from the WiderFace and BCSD datasets, to make our presentation complete, Fig. \ref{fig:more_collision_images} shows various collision image pairs randomly sampled from the other 4 of 6 datasets that we have worked on.

\clearpage
\section{D. Security Implications and Application Scenarios}
\label{app:security}

This section formalizes the security implications of NIC-induced collisions. We do not claim that such collisions break a cryptographic hash or digital signature. Instead, the vulnerability arises when an NIC encoder is used as a canonicalizer to authenticate an uncompressed image. In this setting, the compressed representation may not bind an authenticator uniquely to the semantic content of the original image.

\paragraph{Canonicalization-based authentication protocol.}
Let $C$ denote a deterministic NIC encoder, $H$ a cryptographic hash function, and $(\mathsf{Sign},\mathsf{Verify})$ a secure digital-signature scheme. To authenticate an uncompressed image $x$, a trusted party computes
\begin{equation}
    c=C(x), \qquad d=H(c), \qquad
    \sigma=\mathsf{Sign}_{sk}(d),
\end{equation}
and stores or publishes $(d,\sigma)$. Given a raw candidate image $x'$, a verifier recomputes $d'=H(C(x'))$ and accepts it if
\begin{equation}
    \mathsf{Verify}_{pk}(\sigma,d')=1.
    \label{eq:security-verification}
\end{equation}
After verification, the application displays, archives, or processes the submitted raw image $x'$, rather than decoding and using only the authenticated bitstream $c$.

This protocol requires a \emph{semantic-binding} property: a computationally bounded adversary should not be able to produce an image $x'$ that is semantically different from $x$ while still passing \eqref{eq:security-verification}. Let
$\mathsf{SemDiff}(x,x')=1$ indicate an application-relevant semantic change, such as a modified document amount, identity, digit, or object. The adversary succeeds if
\begin{equation}
    \mathsf{SemDiff}(x,x')=1
    \quad\land\quad
    \mathsf{Verify}_{pk}
    \bigl(\sigma,H(C(x'))\bigr)=1.
\end{equation}
Our attack constructs $x_{\mathrm{adv}}$ such that
\begin{equation}
    C(x_{\mathrm{adv}})=C(x)
    \quad\text{and}\quad
    \mathsf{SemDiff}(x,x_{\mathrm{adv}})=1.
\end{equation}
Consequently, $H(C(x_{\mathrm{adv}}))=H(C(x))$, and the original signature is verified for $x_{\mathrm{adv}}$. The adversary neither finds a collision in $H$ nor forges $\sigma$; rather, the NIC representation fails to provide a binding commitment to the raw image.

\paragraph{Blockchain-based image commitments.}
A future blockchain application may use
$\mathsf{id}(x)=H(C(x))$ as an image identifier, approval token, or chain commitment while storing the raw image in a transaction or in external storage. For example, a benign image $x$ may first be inspected and associated with an approved identifier $\mathsf{id}(x)$. A malicious worker can then submit $x_{\mathrm{adv}}$ with the same identifier. If the validators use only $\mathsf{id}(x)$ to authorize the update, the application can accept $x_{\mathrm{adv}}$ as the previously approved image. The blockchain still correctly records the new transaction; the failure occurs in the application-level binding between the on-chain identifier and the raw image. Similarly, when only $\mathsf{id}(x)$ is recorded on-chain, the worker can present $x$ or $x_{\mathrm{adv}}$ as an opening of the same commitment.

\paragraph{Signed raw evidence.}
A camera, notary, or evidence-collection system may sign $H(C(x))$ to reduce the amount of data covered by a signature while retaining the original raw image for later inspection. An attacker who constructs $x_{\mathrm{adv}}$ can reuse the signature of $x$, causing a semantically modified raw image to pass verification. The signature remains cryptographically valid, but it no longer proves which raw image was originally endorsed. This weakens both the integrity and non-repudiation of the raw evidence.

\paragraph{Document archives.}
An archive may retain high-resolution documents in raw or PNG form while using $H(C(x))$ for integrity checking, deduplication, or version identification. If a submitted document is validated by recompression, a colliding document can be accepted as an existing archived item even if it contains a modified amount, name, or other critical field. This scenario does not apply if the archive also authenticates the exact bytes of the stored raw file.

\paragraph{Content-addressed metadata.}
The ownership, licensing, approval status, provenance, or trust labels may be indexed by $H(C(x))$. A semantically modified image with the same NIC representation can then inherit metadata assigned to the original image. The vulnerability is particularly relevant when downstream systems process the submitted raw image after looking up its metadata through the compression-derived identifier.

These scenarios are prospective because NIC codecs are not yet widely deployed in such protocols. Nevertheless, they identify an important design requirement: an NIC representation should not be used as a canonical commitment to an uncompressed image without an explicit semantic-binding analysis. 


\clearpage



\section{E. Whole Image Swapping Attack under Relaxed Conditions} 
\label{app:whole_image_swap}

In this set of experiments, we perturb source images $x_{{src}}$ to generate adversarial images $x_{{adv}}$ that produce bitstreams identical to those of target images $x_{{tgt}}$, while the images $x_{{adv}}$ still look like $x_{{src}}$. We still apply the proposed patch swap attack algorithm, just make $x_{tgt}=x_{orig}$, and the full images $x_{src}$ replace the small patches.
The ``relaxed condition'' is that we bypass pixel normalization during the optimization procedure. 

In this case, because it is usually easy to generate collision images, we use the attack success rate (ASR) to measure the attack performance or the collision vulnerability. 
The ASR results are presented in Table~\ref{tab:asr_model_attack1}. The results indicate that most of the NIC models suffer from this whole image swapping vulnerability. 

Furthermore, NIC models were found to be inherently robust against conventional attack methods such as the Projected Gradient Descent (PGD) attack algorithm and the Carlini-Wagner (CW) attack algorithm.  JPEG compression exhibited strong robustness to bitstream collision attacks in all attack algorithms tested. 

Table~\ref{tab:ssim_model_attack1} presents the quality metrics for the successful adversarial examples $x_{{adv}}$ generated by our swap algorithm. In this table, $SSIM(x_{{adv}}, x_{{tgt}})$ denotes the distance between the adversarial and target images, while $SSIM(x_{{adv}}, x_{{src}})$ indicates the distance between the source image and the adversarial image. The results show that $SSIM(x_{{adv}}, x_{{tgt}})$ is consistently small, which means that the adversarial images are perceptually distinct from the target images, despite having identical compressed bitstreams. In contrast, the larger values of $SSIM(x_{{adv}}, x_{{src}})$ indicate that the adversarial images visually resemble the source images from which they are derived.

\begin{figure*}[htbp]
\centerline{\includegraphics[height=8cm]{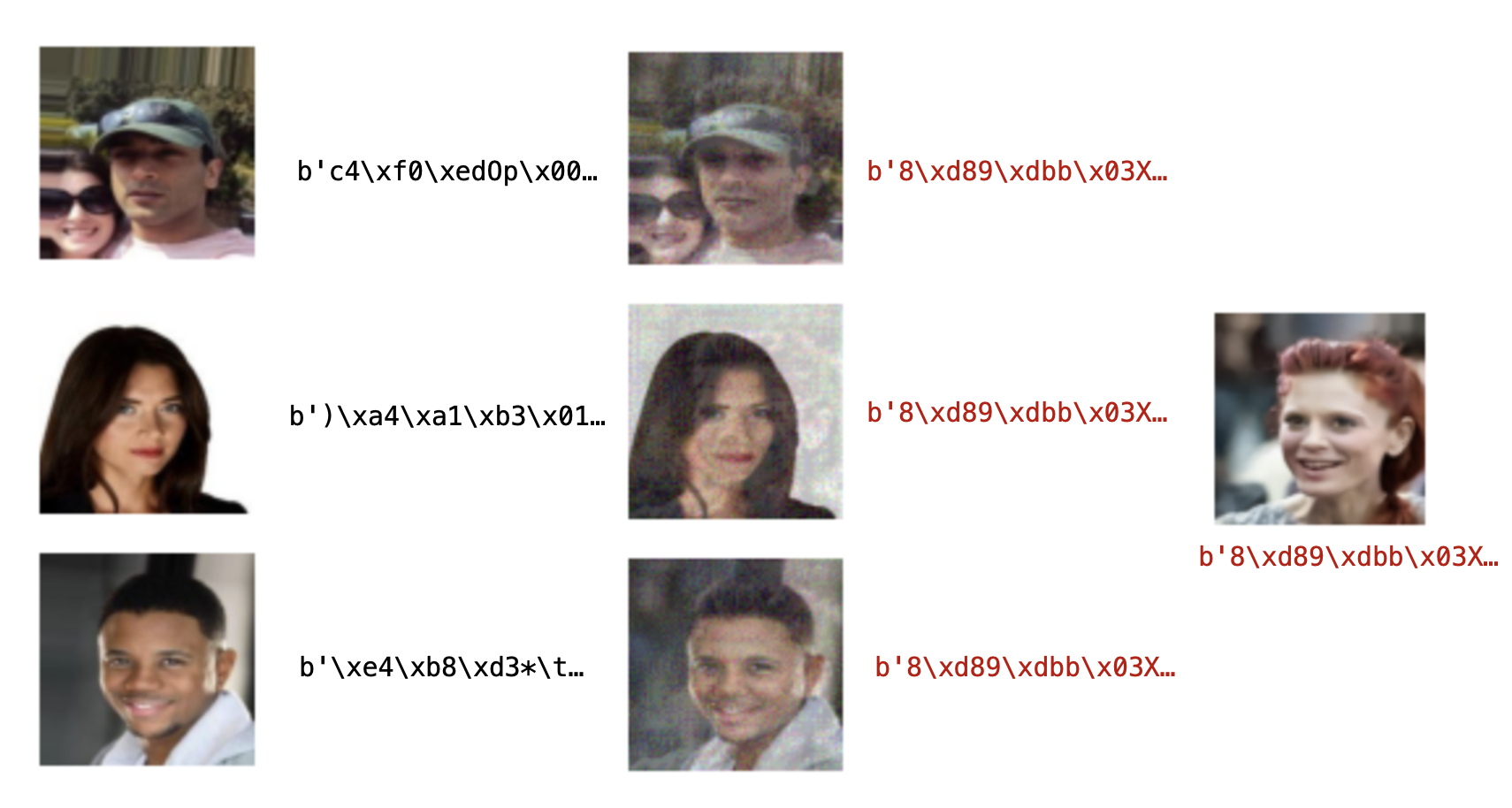}}
\caption{Images from the CelebA dataset with their corresponding compressed bitstreams generated with the Scale Hyperprior (SH) model.
Source Images and their compressed bitstreams (left). Adversarial Images and their compressed bitstreams (center). Target Image and its compressed bitstream (right).}
\label{sh_celeba}
\end{figure*}

\begin{figure*}[htbp]
\centerline{\includegraphics[height=8cm]{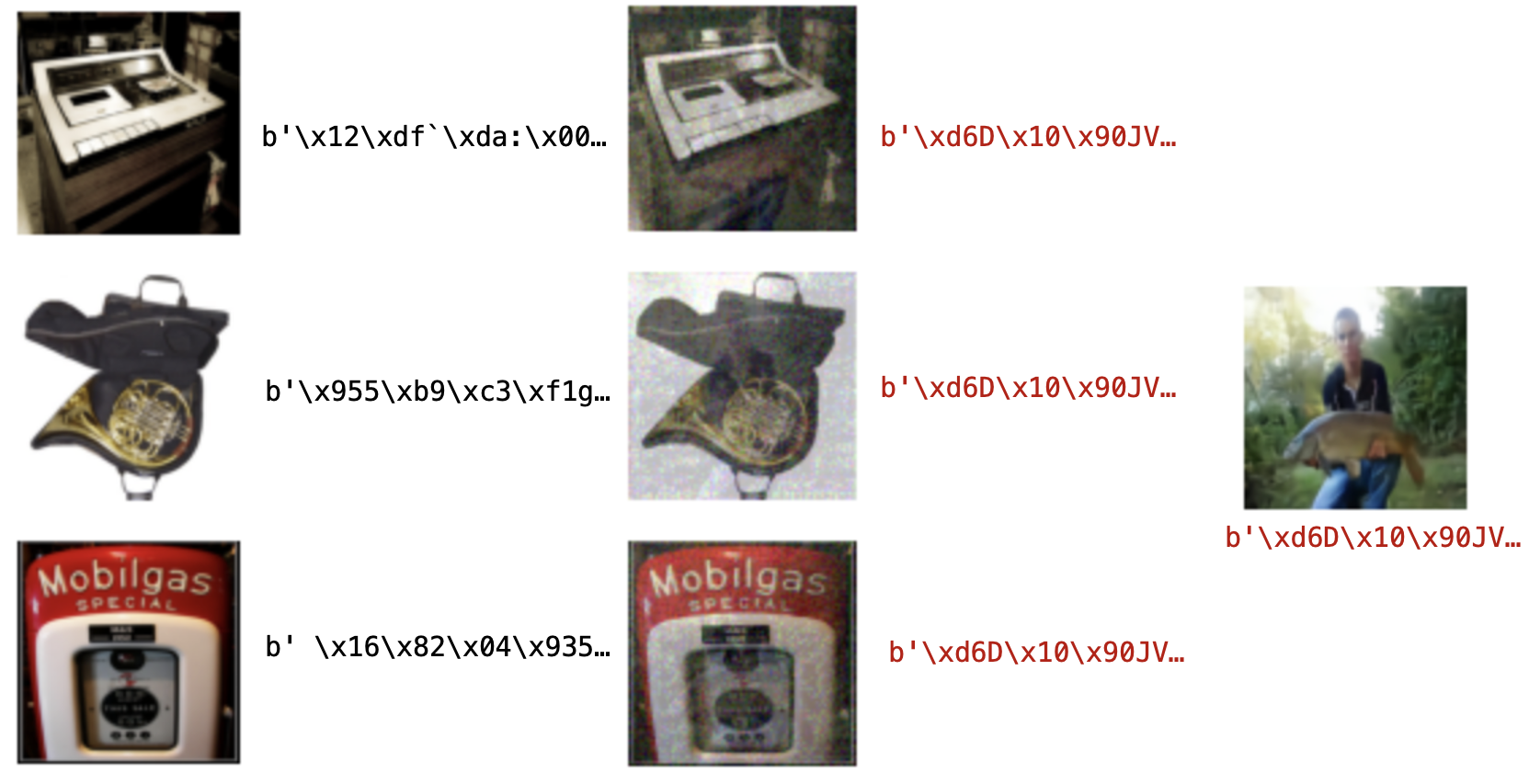}}
\caption{Images from the ImageNet dataset with their corresponding compressed bitstreams generated with the Scale Hyperprior (SH) model.
Source Images and their compressed bitstreams (left). Adversarial Images and their compressed bitstreams (center). Target Image and its compressed bitstream (right).}
\label{sh_imagenet}
\end{figure*}

\begin{figure*}[htbp]
\centerline{\includegraphics[height=8cm]{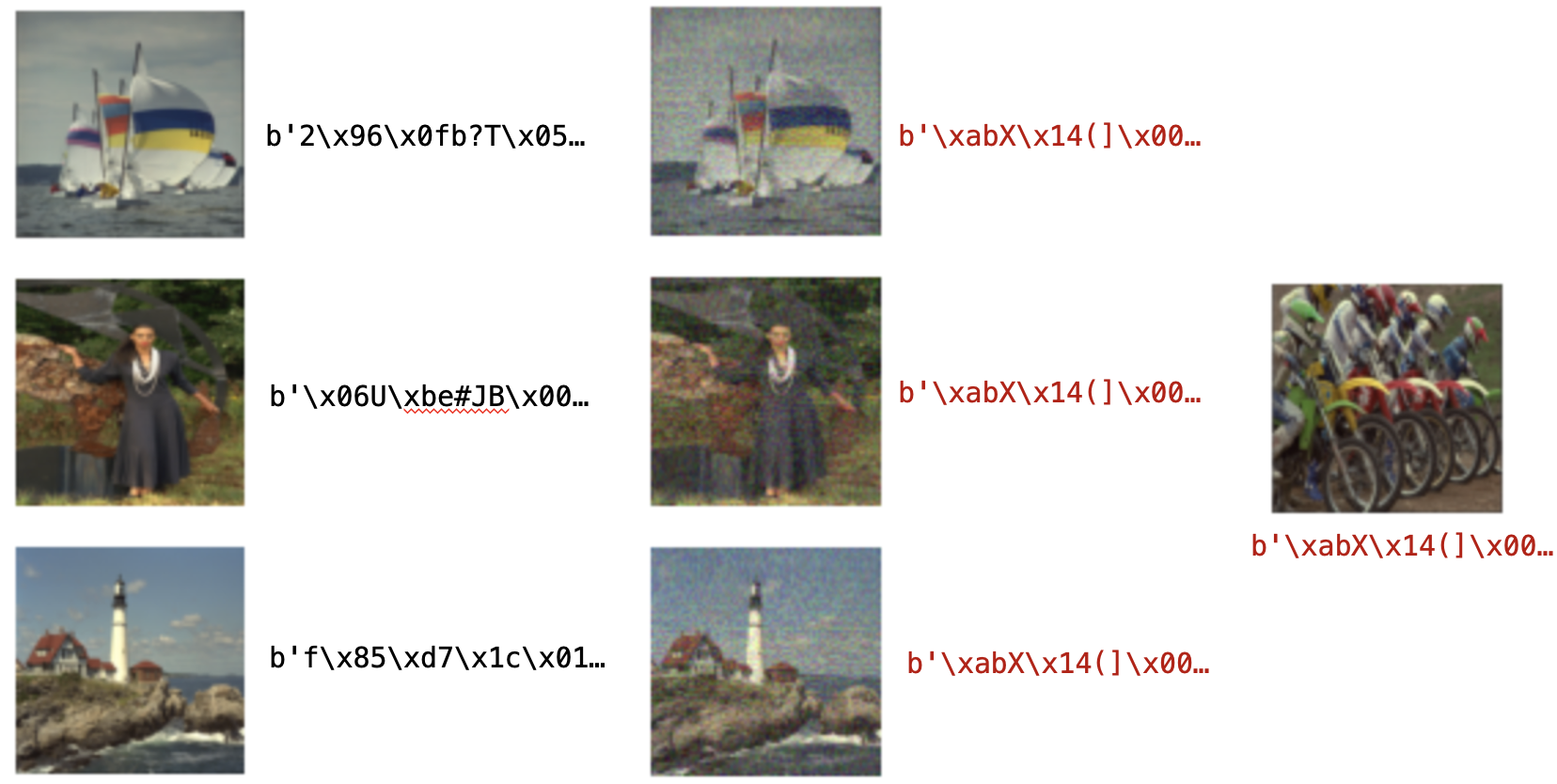}}
\caption{Images from the Kodak dataset with their corresponding compressed bitstreams generated with the Scale Hyperprior (SH) model.
Source Images and their compressed bitstreams (left). Adversarial Images and their compressed bitstreams (center). Target Image and its compressed bitstream (right).}
\label{sh_kodak}
\end{figure*}

Figs. \ref{sh_celeba} - \ref{sh_kodak} show samples of source images $x_{src}$, adversarial images $x_{adv}$, and target images $x_{tgt}$, as well as their compressed bitstreams. All images $x_{adv}$ have bitstream collisions with the target images.

\begin{table*}
\centering
\begin{tabular}{|c|c|c|c|c||c|c|c||c|c|c|}\hline
  \multicolumn{2}{|c}{Attack Alg}& \multicolumn{3}{|c||}{Swap (ours)}& \multicolumn{3}{|c||}{PGD and CW} \\\hline \hline
     QF & NIC & CelebA & ImageNet & Kodak &  CelebA & ImageNet & Kodak \\ \hline
    & FP-GDN &   1.00 & 1.00 & 1.00 &     0 & 0 & 0  \\
   1 &  FP-ReLU &  1.00 & 1.00 & 1.00 &    0 & 0 & 0    \\
     & SH &  0.19 & 0.05 & 0.33   & 0 &  0 & 0  \\
     \hline
 & FP-GDN & 1.00& 1.00& 1.00& 0& 0& 0\\
 2& FP-ReLU & 1.00& 1.00& 1.00& 0& 0& 0\\
 & SH & 0.11 & 0.04 & 0.17 & 0 & 0 & 0    \\
 \hline
 & FP-GDN & 1.00& 1.00& 1.00& 0& 0 & 0 \\
 3& FP-ReLU & 1.00& 1.00& 1.00& 0& 0& 0 \\
 & SH & 0& 0& 0& 0 & 0 & 0    \\
 \hline
 & FP-GDN & 0.32 & 0.94 & 0.92 & 0& 0& 0 \\
 4& FP-ReLU & 0.32 & 0.94 & 0.92 & 0 & 0   & 0 \\
 & SH & 0& 0& 0& 0 & 0 & 0     \\
\hline
Any & JPEG & 0 & 0 & 0 & 0 & 0 & 0 \\
 \hline

 \end{tabular}
        \caption{Attack Success Rate (ASR) of 3 attack algorithms (Our Swap, PGD, CW) applied to various NIC Models plus a JPEG model over 3 datasets (CelebA, ImageNet, Kodak) for full image swap. QF denotes compression quality factor.}
    \label{tab:asr_model_attack1}
\end{table*}

\begin{table*}
\centering
\begin{tabular}{|c|c|c|c|c||c|c|c|}\hline
   &\multicolumn{1}{|c|}{} & \multicolumn{3}{|c||}{$SSIM(x_{adv}, x_{src})$} & \multicolumn{3}{|c|}{$SSIM(x_{adv}, x_{tgt})$} \\ \hline
   QF&\multicolumn{1}{|c|}{NIC Model}& \multicolumn{1}{|c|}{CelebA}& \multicolumn{1}{|c|}{ImageNet}& \multicolumn{1}{|c||}{Kodak} & 
   \multicolumn{1}{|c|}{CelebA}& \multicolumn{1}{|c|}{ImageNet}& \multicolumn{1}{|c|}{Kodak}  
  \\\hline
  
   &FP-GDN &  0.71$\pm$0.03& 0.71$\pm$0.07& 0.72$\pm$0.09& 
0.19$\pm$0.04& 0.09$\pm$0.04& 0.11$\pm$0.17\\
  
   1&FP-ReLU &   0.70$\pm$0.04& 0.72$\pm$0.09&   0.73$\pm$0.08&
0.18$\pm$0.03&  0.08$\pm$0.04&  0.11$\pm$0.19\\

   &SH &   0.70$\pm$0.02&  0.71$\pm$0.09&     0.72$\pm$0.08&
  
0.18$\pm$0.04&  0.08$\pm$0.04&    0.12$\pm$0.18\\
\hline

   &FP-GDN &  0.71$\pm$0.04& 0.73$\pm$0.06& 0.72$\pm$0.08& 
0.17$\pm$0.06& 0.09$\pm$0.03& 0.11$\pm$0.19\\
  
   2&FP-ReLU &   0.70$\pm$0.03& 0.72$\pm$0.06&   0.72$\pm$0.08&
0.18$\pm$0.05&  0.09$\pm$0.02&  0.12$\pm$0.19\\

   &SH &   0.70$\pm$0.03&  0.74$\pm$0.06&     0.72$\pm$0.07&
  
0.16$\pm$0.06&  0.08$\pm$0.02&    0.12$\pm$0.18\\
\hline

   &FP-GDN &  0.70$\pm$0.05& 0.75$\pm$0.05& 0.71$\pm$0.08& 
0.15$\pm$0.07& 0.08$\pm$0.03& 0.11$\pm$0.0\\
  
   3&FP-ReLU &   0.70$\pm$0.05& 0.72$\pm$0.06&   0.72$\pm$0.08&
0.16$\pm$0.07&  0.09$\pm$0.03&  0.12$\pm$0.19\\

   &SH &   -&  -&     -&
  
-&  -&    -\\
\hline

   &FP-GDN &  0.70$\pm$0.04& 0.72$\pm$0.07& 0.71$\pm$0.08& 
0.17$\pm$0.04& 0.09$\pm$0.03& 0.12$\pm$0.0\\
  
   4&FP-ReLU &   0.70$\pm$0.03& 0.73$\pm$0.04&   0.71$\pm$0.09&
0.16$\pm$0.05&  0.09$\pm$0.04&  0.13$\pm$0.18\\

   &SH &   -&  -&     -&
  
-&  -&    -\\
\hline
     \end{tabular}
        \caption{$SSIM$ distance of  adversarial images $x_{adv}$ from $x_{tgt}$ or $x_{src}$. Each entry $\mu \pm \sigma$ means average $SSIM$ distance $\mu$ with standard deviation $\sigma$. The dash '$-$' means no successful $x_{adv}$ found.}
    \label{tab:ssim_model_attack1}

\end{table*}

\end{document}